\documentclass[11pt,a4paper]{article}
\usepackage{jheppub}
\usepackage[T1]{fontenc}
\usepackage[utf8]{inputenc}
\usepackage{lmodern}
\usepackage{mathtools,bm}
\usepackage{placeins,needspace}

\ifdefined\IfFormatAtLeastTF
  \newcommand{\startembeddedbibliography}{%
    \begin{filecontents*}[overwrite]{main-references.bib}}
\else
  \usepackage{filecontents}
  \newcommand{\startembeddedbibliography}{%
    \begin{filecontents*}{main-references.bib}}
\fi
\hypersetup{pdftitle={Transverse momentum broadening in QCD matter with finite boundaries},
 pdfsubject={Analytical manuscript draft; author details and numerical figures pending}}
\newcommand{\dd}{\mathrm d}
\newcommand{\ii}{\mathrm i}
\newcommand{\K}{\mathcal K}
\newcommand{\qhat}{\hat q}

\DeclareMathOperator{\erf}{erf}
\DeclareMathOperator{\arsinh}{arsinh}
\numberwithin{equation}{section}
\allowdisplaybreaks[1]
\title{Transverse momentum broadening in QCD matter with finite boundaries}
\author[a,b]{Erik Carri\'o}
\author[c]{Xo\'an Mayo L\'opez}
\author[a,b]{Daniel Pablos}

\affiliation[a]{Departamento de F\'isica, Universidad de Oviedo,
Avda. Federico Garc\'ia Lorca 18, 33007 Oviedo, Spain}
\affiliation[b]{Instituto Universitario de Ciencias y Tecnolog\'ias Espaciales
de Asturias (ICTEA), Calle de la Independencia 13, 33004 Oviedo, Spain}
\affiliation[c]{Center for Theoretical Physics --- a Leinweber Institute,
Massachusetts Institute of Technology, Cambridge, MA 02139, USA}

\emailAdd{carrioerik@uniovi.es}
\emailAdd{xoanml@mit.edu}
\emailAdd{pablosdaniel@uniovi.es}

\preprint{MIT-CTP/6190}

\abstract{

We study the transverse momentum broadening of an energetic parton in a static QCD medium with finite transverse boundaries, modeled as an elliptic cylinder that mimics the almond-shaped overlap region of a non-central heavy-ion collision. Expanding around the exact solution for a homogeneous brick with the same path length, we compute the reduced density matrix of the parton to first order in the difference between the two geometries, with multiple scatterings resummed to all orders, and validate it against the full numerical solution. While the mean transverse momentum vanishes, the jet quenching parameters along the two transverse directions differ, reflecting the inequivalence of the bounded and unbounded directions, even for propagation along the principal axes. For oblique propagation, the boundaries also generate a non-vanishing third moment. At large energy, with a momentum-transfer cutoff $\Lambda^2=E\mu$, where $\mu$ is the screening mass, the difference between the two jet quenching parameters approaches a finite, energy-independent value, while the third moment is suppressed as $\log^2(E/\mu)/E$. Finite medium boundaries thus provide a geometric source of anisotropy and skewness in momentum broadening, with implications for jet tomography, particularly in peripheral heavy-ion and light-ion collisions.
}

\keywords{Jet quenching, quark-gluon plasma, transverse momentum broadening}

\begin{document}
\maketitle
\raggedbottom

\section{Introduction}\label{sec:introduction}

Energetic partons produced in heavy-ion collisions develop into multi-partonic states as they propagate through the quark-gluon plasma (QGP), a deconfined state of QCD matter that exhibits the dynamics of an ultrarelativistic, almost perfect fluid~\cite{Busza:2018rrf}. Their interactions with the medium modify both their momentum distribution and the radiation they emit. Because these modifications accumulate along the parton trajectories, the resulting jets, observed as collimated sprays of hadrons, probe the spatial structure and evolution of the QGP. See Refs.~\cite{Apolinario:2022vzg,Wang:2025lct} for reviews. Jets complement the information carried by soft hadrons from the bulk medium. Recent proposals include using jet-induced wakes to search for signatures of non-hydrodynamic modes~\cite{Kurkela:2026fiu} and using rare, large-angle scatterings of jet partons to probe the short-distance particulate structure of the QGP implied by the asymptotic freedom of QCD~\cite{Kudinoor:2026wcs}.

Transverse momentum broadening is perhaps the most basic ingredient entering our understanding of jet modifications: it measures the momentum transferred by the medium to the energetic partons, and it controls the dynamics of medium-induced radiation \cite{Baier:1996kr,Baier:1996sk,Zakharov:1996fv}. Most analytical treatments of broadening consider a medium that is homogeneous in the plane transverse to the energetic parton and has a finite extent along its trajectory, the so-called brick. Transverse translational invariance then makes the evolution depend only on the dipole cross section, evaluated at the transverse separation between the parton in the amplitude and in the conjugate amplitude. The resulting distribution captures both the multiple soft 
scattering regime at small transverse momenta and the 
power-law Coulomb tail generated by single hard scatterings 
at large transverse momenta, as systematically studied in 
Ref.~\cite{Barata:2020rdn}. In phenomenological applications, the shape of the medium is usually accounted for by replacing the length of the brick by the path length of the parton through the actual medium~\cite{Salgado:2002cd,Salgado:2003gb,Dainese:2004te}. This captures the dependence of the accumulated broadening on the direction of propagation, but it ignores the fact that the parton, with a finite transverse extent and interacting through a screened potential of finite range, is sensitive to the transverse structure of the medium, and in particular to its boundaries.

The sensitivity of hard probes to the transverse structure of the medium has motivated several extensions of the homogeneous description. Gradient tomography relates asymmetries of the momentum distribution to the production point and the medium profile \cite{He:2020iow}. The coupling of jets to collective flow and transverse gradients has been derived within the opacity expansion \cite{Sadofyev:2021ohn}, and the leading gradient corrections to broadening have been resummed in dense matter \cite{Barata:2022krd}. Treatments in terms of the Wigner distribution make explicit the interplay between spatial propagation and inhomogeneous momentum diffusion \cite{Barata:2022utc,Fu:2022idl,Barata:2025htx}. Related developments address medium-induced radiation in inhomogeneous matter \cite{Barata:2023qds}, jet energy loss in the glasma \cite{Barata:2024xwy}, and anisotropic broadening of heavy quarks in flowing matter \cite{Barata:2025wnp}. Anisotropic momentum broadening, characterized by a jet quenching tensor, has also been studied in the glasma and in anisotropic and out-of-equilibrium QCD matter~\cite{Ipp:2020mjc,Ipp:2020nfu,Avramescu:2023qvv,Boguslavski:2024ezg,Hauksson:2023tze,Barata:2024bqp,Boguslavski:2025ylx,Barata:2025agq,Barata:2025wnp,Danhoni:2026gve,Danhoni:2026wjl,Avramescu:2026fgv}. These studies show that jets carry spatial and directional information that is not captured by a single scalar measure of the accumulated transverse momentum.

In this work, we study a complementary source of such information: the finite boundaries of the medium.\footnote{The sensitivity of energetic probes to the transverse geometry of the system, and its imprint on the azimuthal anisotropy of the produced particles, has previously been studied through the correlation between the orientation of a color dipole and its impact parameter in pp and pA collisions~\cite{Kopeliovich:2008nx,Iancu:2017fzn}, and through a quantum-mechanical sum-over-paths mechanism in a finite medium~\cite{Carrio:2026xrr}.} A sharp boundary cannot be described by a uniformly small gradient, so we retain the full geometric profile in the scattering kernel. We model the medium as an elliptic cylinder of constant density, mimicking the almond-shaped overlap region of a non-central collision as seen by a parton produced at mid-rapidity. The ellipse lies in the plane spanned by the direction of propagation and one of the transverse coordinates, while the medium is unbounded along the beam axis. Since the brick problem can be solved exactly, we expand the evolution of the parton density matrix around a reference brick whose length matches the in-medium path of the parton, and compute the first correction induced by the boundaries in a Dyson series. Multiple scatterings are resummed to all orders through the brick evolution, both in the reference solution and in the first-order correction, and no harmonic approximation is made for the screened interaction.

We obtain the final transverse momentum distribution to first order in the boundary correction and validate it against the full numerical solution of the density-matrix evolution. We then compute its first three moments. The mean transverse momentum vanishes, but the broadening becomes anisotropic: the jet quenching parameters along the two transverse directions differ, reflecting the inequivalence of the bounded and unbounded directions of the medium. These directional jet quenching parameters measure the density of scattering centers within the interaction range of the parton, averaged over its transverse position. When the ellipse is tilted with respect to the direction of propagation, the boundaries also generate a non-vanishing odd moment, $\langle p_1\bm p^2\rangle$, which is absent in the brick. At large parton energy, with the standard energy-dependent cutoff on the momentum transfer, the difference between the two directional jet quenching parameters approaches a finite, energy-independent value, while the odd moment is suppressed as $\log^2(E/\mu)/E$.

The rest of the paper is organized as follows. In Section~\ref{sec:setup}, we introduce the evolution of the parton density matrix in the collinear approximation and define the elliptic medium. In Section~\ref{sec:distribution}, we derive the first boundary correction to the transverse momentum distribution and assess its accuracy against the full numerical solution. The moments of the distribution and the directional jet quenching parameters are computed in Section~\ref{sec:pheno}, along with their large-energy behavior. We conclude and look ahead in Section~\ref{sec:conclusions}. The numerical method and additional parameter scans are presented in Appendices~\ref{sec:appdensnum}--\ref{sec:appdeltaqhat}.

\section{Transverse momentum broadening in finite QCD matter}\label{sec:setup}

The purpose of this Section is to present the setup on top of which our calculations develop. Subsection~\ref{sec:formalism} briefly introduces the standard, well-known theoretical formalism for studying the transverse momentum broadening of a highly energetic parton propagating through dense QCD matter. What is not standard, and constitutes the essential novelty of this work, is the consideration of a non-trivial medium geometry, the finite elliptic medium introduced in Subsection~\ref{sec:geometry}, that contains the dense QCD matter the energetic parton probes.

\subsection{High-energy parton propagation in QCD matter}
\label{sec:formalism}

 Following the BDMPS-Z approach~\cite{Baier:1996kr,Baier:1996sk,Zakharov:1996fv}, we resum the multiple interactions of the parton with the medium at the amplitude level. We choose our coordinate system such that the parton is produced in a hard scattering at $z=0$ and propagates predominantly along the positive $\hat{z}$ direction, with longitudinal momentum $p_z\simeq E$, where $E$ denotes its energy.

We model the medium as a classical stochastic color field generated by massive quasiparticle sources, whose recoil is neglected. Assuming the medium to be static, the background field in momentum space can be written as~\cite{Sadofyev:2021ohn,Barata:2022krd,Barata:2023qds}
\begin{align}\label{eq: A field}
    gA^{a\mu}_{\rm ext}(s) = \delta^{\mu 0} (2\pi) \delta(s_0) V(s) \int_{z,\boldsymbol{x}} e^{i s_z z - i \boldsymbol{s}\cdot\boldsymbol{x}} \, \hat{\rho}^a(\boldsymbol{x},z) \, ,
\end{align}
where $s$ is the exchanged four-momentum. Here, $\hat{\rho}^a(\boldsymbol{x},z)$ denotes the color charge density of the sources in the medium, while $V(s)$ is the model-dependent scattering potential governing their interaction with the propagating parton and accounting for in-medium screening effects. Throughout this work, we adopt the Gyulassy-Wang (GW) model~\cite{Gyulassy:1993hr},
\begin{align}
    V(s) = \frac{g^2}{s^2-\mu^2} \, ,
\end{align}
where $g$ is the effective strong coupling in the medium and $\mu$ is the screening scale, or Debye mass, related to the temperature of the medium. Throughout this manuscript, bold symbols denote two-dimensional vectors in the plane transverse to the initial parton direction, with their unbolded counterparts denoting the corresponding magnitudes, e.g.\ $r=|\bm r|$. We also introduce the shorthand notation $\int_{\bm k}\equiv\int\dd^2\bm k/(2\pi)^2$ and $\int_k\equiv\int\dd k/(2\pi)$ for momentum integrals, and $\int_{\bm x}\equiv\int\dd^2\bm x$ and $\int_z\equiv\int\dd z$ for coordinate integrals.

Let us briefly summarize how the resummation of multiple in-medium scatterings is performed at the amplitude level, referring the reader to Ref.~\cite{Casalderrey-Solana:2007knd} for a detailed derivation. In what follows, we consider a quark for definiteness. The starting point is the assumption that the energy of the propagating quark $E$ is much larger than any of the relevant transverse momentum scales, collectively denoted by $\bot$, and the characteristic momentum scales of the medium. The longitudinal components of the intermediate momenta can then be integrated out by residues. Under the standard assumption that the characteristic longitudinal separation between scattering centers $\Delta z$ satisfies $\Delta z\,\mu\gg 1$,\footnote{See Ref.~\cite{Berg:2026tnk} for an extension beyond this limit at first order in opacity.} the contributions from the poles of the scattering potentials are exponentially suppressed for separated scatterings. Thus, to the accuracy of interest, it suffices to retain the poles of the intermediate parton propagators corresponding to forward propagation. We then expand the resulting expression in inverse powers of the quark energy, neglecting energy-suppressed corrections except for those appearing in the longitudinal Fourier phases and scaling as $\bot^2\Delta z/E$, which are enhanced by the longitudinal extent of the medium and are therefore kept to all orders. Within this approximation, the resummed amplitude can be expressed in terms of a two-dimensional effective in-medium propagator as
\begin{equation}
    i M(p) = \lim_{z_{\rm out}\to \infty} \int_{\boldsymbol{p}_{\rm in}} e^{i \frac{\boldsymbol{p}^2}{2E}z_{\rm out}} \, \mathcal{G}(\boldsymbol{p},z_{\rm out};\boldsymbol{p}_{\rm in},0) J(E,\boldsymbol{p}_{\rm in}) \,,
\end{equation}
where $z_{\rm out}$ is an auxiliary longitudinal coordinate taken beyond the extent of the medium, and $J$ is the source function encoding the details of the hard process producing the energetic parton, whose dependence on the longitudinal momentum is assumed to be sufficiently smooth to be neglected in the corresponding contour integration. The coordinate-space representation of the effective propagator $\mathcal{G}$ is given by the standard path integral~\cite{Casalderrey-Solana:2007knd}
\begin{equation}
 \mathcal G(\bm y,z;\bm y_i,z_i)
 =\int_{\bm r(z_i)=\bm y_i}^{\bm r(z)=\bm y}\mathcal D\bm r\,
 \exp\left[\frac{\ii E}{2}\int_{z_i}^{z}\dd \tau\,\dot{\bm r}^{\,2}\right]
 \mathcal P\exp\left[\ii \int_{z_i}^{z}\dd \tau\,
 t^a g A^0_a(\bm r(\tau),\tau) \right],
 \label{eq:single-propagator}
\end{equation}
where $t^a$ are the color generators in the fundamental representation, $\mathcal P$ denotes path ordering and we are omitting the fundamental color indices of the propagator to alleviate notation. Within these approximations, the background field reads $gA^0_a(\bm x,z) =\int_{\bm y}\hat{\rho}^a(\bm y,z) v(\bm x-\bm y)$, where we have introduced the effective transverse scattering potential $v$, obtained from $V$ by neglecting the energy-suppressed longitudinal momentum transfer. In the GW model, this potential and its Fourier transform read
\begin{equation}
 v(\bm k)=-\frac{g^2}{k^2+\mu^2},\qquad
 v(\bm x)=-\frac{g^2}{2\pi}K_0(\mu x),
 \label{eq:gw}
\end{equation}
where $K_0$ is the modified Bessel function of the second kind.

The final-state parton distribution is obtained by squaring the amplitude, summing over final and averaging over initial quantum numbers. Since the medium is modeled by a stochastic background field, the squared amplitude must also be averaged over the ensemble of field configurations, a procedure commonly referred to as medium averaging and denoted by $\langle\cdot\rangle$. One thus obtains the standard expression for the final-state parton distribution differential in the energy $E$ and final transverse momentum $\bm p$~\cite{Casalderrey-Solana:2007knd},
\begin{align}
 \frac{\dd N}{\dd E\,\dd^2\bm p}
 &=\frac1{2(2\pi)^3}
 \int_{\bm y,\bar{\bm y},\bm y_i,\bar{\bm y}_i}
 e^{-\ii\bm p\cdot(\bm y-\bar{\bm y})}
 \frac1{N_c}\left\langle\operatorname{Tr}
 \mathcal G^\dagger(\bar{\bm y},z_{\rm out};\bar{\bm y}_i,0)
 \mathcal G(\bm y,z_{\rm out};\bm y_i,0)\right\rangle
 \notag\\*
 &\quad\times\int_{\bm p_{\rm in},\bar{\bm p}_{\rm in}}
 e^{\ii\bm p_{\rm in}\cdot\bm y_i-\ii\bar{\bm p}_{\rm in}\cdot\bar{\bm y}_i}
 J(E,\bm p_{\rm in})J^*(E,\bar{\bm p}_{\rm in}).
 \label{eq:source-convolution}
\end{align}
Here, $\bm y$ and $\bar{\bm y}$ are the final transverse coordinates of the propagating quark in the amplitude and its conjugate respectively, while the corresponding initial coordinates $\bm y_i$ and $\bar{\bm y}_i$ are integrated over in the convolution with the source functions. The trace runs over the fundamental color indices of the propagators, which have been left implicit for notational simplicity. As can be seen from Eq.~\eqref{eq:source-convolution}, the details of the hard production process enter through the source functions, while the effects of the subsequent in-medium propagation are entirely encoded in the normalized correlator of two effective propagators,
\begin{equation}
 S^{(2)}(\bm y,\bar{\bm y},z;\bm y_i,\bar{\bm y}_i,z_i)
 =\frac1{N_c}\left\langle\operatorname{Tr}
 \mathcal G^\dagger(\bar{\bm y},z;\bar{\bm y}_i,z_i)
 \mathcal G(\bm y,z;\bm y_i,z_i)\right\rangle .
 \label{eq:S-definition}
\end{equation}

To perform the medium average, we assume the background field to have vanishing mean and obey Gaussian white-noise statistics, with its two-point correlator given by
\begin{equation}
 g^2\langle A^0_a(\bm y,z)A^0_b(\bar{\bm y},z')\rangle
 =\frac{\delta_{ab}}{2N_c}\delta(z-z')\int_{\bm x}
 \rho(\bm x,z)v(\bm y-\bm x)v(\bar{\bm y}-\bm x),
 \label{eq:field-average}
\end{equation}
where $\rho(\bm x,z)$ denotes the number density of scattering centers, which are assumed to be in the fundamental representation. Exploiting the longitudinal locality of Eq.~\eqref{eq:field-average}, one can expand the in-medium propagators over an infinitesimal longitudinal interval and perform the medium average over this interval independently of their previous evolution. This procedure leads to the well-known evolution equation for the two-propagator correlator~\cite{Barata:2022utc},
\begin{align}
 \partial_z S^{(2)}(\bm y,\bar{\bm y},z;\bm y_i,\bar{\bm y}_i,z_i)
 &=\left[\frac{\ii}{2E}
 (\nabla_{\bm y}^2-\nabla_{\bar{\bm y}}^2)
 +\K(\bm y,\bar{\bm y},z)\right]S^{(2)}(\bm y,\bar{\bm y},z;\bm y_i,\bar{\bm y}_i,z_i),
 \label{eq:S-evolution}
\end{align}
where the first term in the square brackets accounts for the free transverse evolution of the parton, while the effects of its interactions with the medium are encoded in the kernel
\begin{align}
 \K(\bm y,\bar{\bm y},z)
 &=-\frac{C_F}{4N_c}\int_{\bm x}\rho(\bm x,z)
 [v(\bm y-\bm x)-v(\bar{\bm y}-\bm x)]^2\notag\\*
 &=-\frac{C_Fg^4}{16N_c\pi^2}\int_{\bm x}\rho(\bm x,z)
 [K_0(\mu|\bm y-\bm x|)-K_0(\mu|\bar{\bm y}-\bm x|)]^2.
 \label{eq:kernel}
\end{align}
Note that the kernel vanishes at coincident transverse coordinates, $\K(\bm y,\bm y,z)=0$, as a consequence of the exact cancellation between the so-called real and virtual contributions, corresponding to the two correlated field insertions occurring in different propagators and in the same propagator, respectively. This property ensures probability conservation during the in-medium evolution, as discussed below. Finally, since the propagators must reduce to the identity at equal longitudinal positions, the initial condition for Eq.~\eqref{eq:S-evolution} reads
\begin{equation}
 S^{(2)}(\bm y,\bar{\bm y},0;\bm y_i,\bar{\bm y}_i,0)
 =\delta^{(2)}(\bm y-\bm y_i)
  \delta^{(2)}(\bar{\bm y}-\bar{\bm y}_i).
 \label{eq:initial-propagator}
\end{equation}

This formulation admits a natural interpretation in terms of the reduced density matrix of the propagating quark. Indeed, the combination of the initial sources appearing in Eq.~\eqref{eq:source-convolution}, upon proper normalization, can be identified with the initial density matrix in transverse momentum space, which reduces to $|J\rangle\langle J|$ for a pure initial state. The correlator $S^{(2)}$ can then be understood as the propagator governing the evolution of the reduced density matrix through the medium,
\begin{equation}
 \varrho(\bm y,\bar{\bm y},z)
 =\int_{\bm y_i,\bar{\bm y}_i}
 S^{(2)}(\bm y,\bar{\bm y},z;\bm y_i,\bar{\bm y}_i,0)
 \varrho(\bm y_i,\bar{\bm y}_i,0),
 \label{eq:density-evolution-map}
\end{equation}
where we denote the color-traced reduced density matrix of the quark by $\varrho$, to distinguish it from the number density of scattering centers $\rho$. Within our stochastic description of the medium, averaging over the background field configurations effectively eliminates the medium degrees of freedom. Inserting Eq.~\eqref{eq:S-evolution} into the longitudinal derivative of Eq.~\eqref{eq:density-evolution-map}, one obtains the corresponding evolution equation for the reduced density matrix,
\begin{equation}
 \partial_z\varrho(\bm y,\bar{\bm y},z)
 =\left[\frac{\ii}{2E}(\nabla_{\bm y}^2-\nabla_{\bar{\bm y}}^2)
 +\K(\bm y,\bar{\bm y},z)\right]\varrho(\bm y,\bar{\bm y},z),
 \label{eq:evolution}
\end{equation}
with the initial condition determined by the initial sources as previously discussed. This evolution is trace-preserving, since the free transverse evolution conserves the trace and the interaction kernel vanishes at coincident transverse coordinates. This makes explicit the connection with the open quantum system approach to jet quenching, in which the in-medium dynamics of jets and energetic partons is formulated at the level of their reduced density matrices~\cite{Vaidya:2020cyi,Vaidya:2020lih,Mehtar-Tani:2025xxd}; see Refs.~\cite{Barata:2023uoi,Arleo:2026urv} for applications of this framework to momentum broadening and quantum decoherence.

To specify the initial condition, we model the production sources by a Gaussian wave packet in transverse momentum space, allowing for both singlet and octet components of the initial color density matrix,
\begin{equation}
 \sum_{\rm sources}\frac{1}
 {2(2\pi)^3 } J(E,\bm p_{\rm in})J^*(E,\bar{\bm p}_{\rm in})
 =\frac{\dd N^{(0)}}{\dd E}\,
 \frac{\bm 1+n^at^a}{2\pi\omega^2}
 \exp\left[-\frac{p_{\rm in}^2+\bar p_{\rm in}^2}{4\omega^2}\right].
 \label{eq:initial-sources}
\end{equation}
Here, $\dd N^{(0)}/\dd E$ is the initial energy distribution, $\omega$ sets the width of the initial transverse momentum distribution, and the coefficients $n^a$ parametrize the octet component. As a consequence of the color-diagonal structure of the background field correlator in Eq.~\eqref{eq:field-average}, the singlet and octet components evolve independently under medium-averaged evolution, as shown in Ref.~\cite{Barata:2023uoi}. Since the final-state momentum distribution is obtained by tracing over the color indices of the evolved density matrix, and the color generators are traceless, only the singlet component contributes to the observable considered here. We can thus set $n^a=0$ in what follows without loss of generality.

Factoring out the initial energy distribution $\dd N^{(0)}/\dd E$ from the source functions in Eq.~\eqref{eq:initial-sources}, one can identify the normalized initial density matrix, which in coordinate space reads
\begin{align}\label{eq:init-density-matrix}
    \varrho(\bm y_i,\bar{\bm y}_i,0)
    =\frac{2\omega^2}{\pi}e^{-\omega^2\left(y_i^2+\bar y_i^2\right)} \, .
\end{align}
With this normalization, the momentum distribution in Eq.~\eqref{eq:source-convolution} can be expressed in terms of the evolved density matrix as
\begin{equation}
 \frac{\dd N}{\dd E\,\dd^2\bm p}
 =\frac{\dd N^{(0)}}{\dd E}\,P(\bm p,z_{\rm out}),\qquad
 P(\bm p,z)=\frac1{(2\pi)^2}\int_{\bm y,\bar{\bm y}}
 e^{-\ii\bm p\cdot(\bm y-\bar{\bm y})}\varrho(\bm y,\bar{\bm y},z).
 \label{eq:yield-density}
\end{equation}
Here, $P(\bm p,z)$ is the probability density for the quark to have transverse momentum $\bm p$ at longitudinal position $z$, corresponding to the diagonal elements of the evolved density matrix in momentum space. As discussed above, the evolution governed by Eq.~\eqref{eq:evolution} preserves the trace of the density matrix, ensuring that $P(\bm p,z)$ remains normalized to unity throughout the in-medium propagation.

It is convenient to introduce the relative $\bm r=\bm y-\bar{\bm y}$ and average $\bm b=(\bm y+\bar{\bm y})/2$ transverse coordinates of the parton in the amplitude and its conjugate. In these variables, the evolution equation~\eqref{eq:evolution} reads
\begin{equation}
 \partial_z\varrho(\bm r,\bm b,z)
 =\left[\frac{\ii}{E}\nabla_{\bm r}\cdot\nabla_{\bm b}
 +\K(\bm r,\bm b,z)\right]\varrho(\bm r,\bm b,z)\,,
 \label{eq:rb-evolution}
\end{equation}
with the initial condition $\varrho(\bm r,\bm b,0)=\frac{2\omega^2}{\pi}e^{-\omega^2\left(2b^2+r^2/2\right)}$. Since the transverse momentum distribution projects onto the same final momentum in the amplitude and its conjugate, the Fourier phase in Eq.~\eqref{eq:yield-density} depends only on the relative coordinate $\bm r$. Thus, upon Fourier transforming the density matrix with respect to the average transverse coordinate $\bm b$, with $\bm q$ its conjugate momentum, $\tilde{\varrho}(\bm r,\bm q, z) = \int_{\bm b}e^{- \ii \bm q \cdot \bm b} \varrho(\bm r,\bm b, z)$, the transverse momentum distribution can be written as
\begin{equation}
 P(\bm p,z)=\frac{1}{(2\pi)^2}\int_{\bm r}
 e^{-\ii\bm p\cdot\bm r}\tilde\varrho(\bm r,\bm q=\bm 0,z),
 \label{eq:probability-mixed}
\end{equation}
where the tilde denotes the mixed representation of the density matrix. As we will see below, the fact that only the $\bm q=\bm 0$ mode enters the transverse momentum distribution will significantly simplify its calculation.

\subsection{Finite elliptic medium}\label{sec:geometry}

In a non-central PbPb collision, the overlap region of the two colliding nuclei exhibits an almond-like shape in the plane transverse to the beam axis, while the matter produced around mid-rapidity is approximately invariant under boosts along the beam direction~\cite{Heinz:2013th}. Motivated by this picture, we construct a simplified model of the medium to isolate the effects of its finite spatial extent on the propagation of a highly energetic parton. Neglecting event-by-event fluctuations, we approximate the profile of the medium in the plane transverse to the beam by an ellipse and, for simplicity, consider a parton produced at its center at mid-rapidity, thus propagating perpendicular to the beam axis. Following the coordinate conventions introduced in the previous subsection, with the $z$ axis aligned with the initial direction of propagation of the parton, the elliptic profile lies in the $(x_1,z)$ plane, while the second coordinate transverse to the parton direction, $x_2$, points along the beam axis. Furthermore, we neglect the expansion of the medium in both the longitudinal and transverse directions with respect to the beam, treating it as static. The approximate boost invariance around mid-rapidity motivates treating the medium as locally homogeneous along $x_2$, provided that both the screening length and the characteristic spatial extent of the propagating parton along this direction remain small compared to the scale over which the medium properties vary. Within this approximation, we take the medium to be infinitely extended along the beam axis. In contrast, we retain its finite extent in the $(x_1,z)$ plane, where the parton necessarily approaches the boundary on its way out.

Under these assumptions, we model the medium as an elliptic cylinder, infinitely extended along the beam axis, with semiaxes $a$ and $b$ in the $(x_1,z)$ plane. In general, the principal axes of the ellipse need not be aligned with the initial direction of propagation of the parton. We parametrize their relative orientation by the angle $\phi$ between the principal axis associated with the semiaxis $b$ and the $z$ axis, such that for $\phi=0$ the semiaxes $a$ and $b$ lie along $x_1$ and $z$ precisely, as illustrated in Fig.~\ref{fig:geometry}.

Following the conventional brick approximation, we consider the matter to be homogeneous and isotropic in its interior, with a constant density of scattering centers $\rho_0$ that drops to zero at the boundary. However, unlike in the standard brick model, where the medium is infinitely extended in the plane transverse to the parton direction and its boundary is located at a fixed longitudinal position $z=L_{\rm br}$, here the finite geometry of the medium introduces a non-trivial dependence of the density on the transverse coordinates. In particular, the density profile of the elliptic medium can be written as
\begin{align}\label{eq:density}
    \rho(\bm x,z)&=\rho_0 \, \Theta(1-Ax_1^2-2Bx_1z-Cz^2) \, ,
\end{align}
\begin{figure}[t]
 \centering
 \includegraphics[scale=0.8]{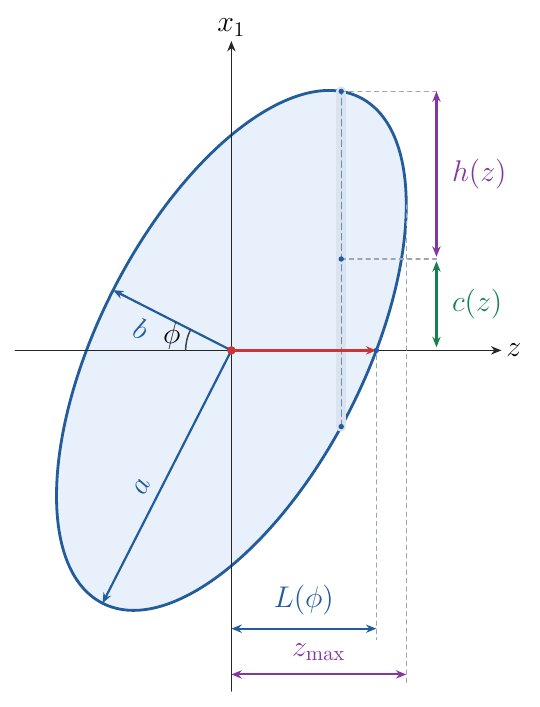}
 \caption{Geometry of the elliptic medium in the plane spanned by the initial direction of propagation of the parton, $z$, and the transverse coordinate $x_1$, perpendicular to the beam. The medium is assumed to be infinite along the beam direction, $x_2$.}
 \label{fig:geometry}
\end{figure}
where we have introduced the geometric coefficients
\begin{align}\label{eq:abc}
    A&=\frac{\cos^2\phi}{a^2}+\frac{\sin^2\phi}{b^2},\qquad
 B=\sin\phi\cos\phi\left(\frac1{a^2}-\frac1{b^2}\right), \qquad
 C&=\frac{\sin^2\phi}{a^2}+\frac{\cos^2\phi}{b^2}.
\end{align}
For later convenience, we define the function $\eta(x_1,z)\equiv\Theta(1-Ax_1^2-2Bx_1z-Cz^2)$, which selects the interior of the rotated ellipse. Note that the absence of any dependence on $x_2$ reflects the infinite extent of the medium along the beam axis. The resulting density profile thus shares the characteristic transverse spatial dependence considered in extensions of the jet quenching formalism to inhomogeneous matter~\cite{Sadofyev:2021ohn,Barata:2022krd,Barata:2023qds,Kuzmin:2023hko}. 

Before proceeding, it is convenient to introduce several geometrical quantities that will enter the calculation of the final-state momentum distribution in Section~\ref{sec:distribution}. At any given longitudinal position $z$ within the medium, the density profile in Eq.~\eqref{eq:density} has support over a finite interval in $x_1$, given by $c(z)-h(z)<x_1<c(z)+h(z)$. The center and half-width of the corresponding transverse slice of matter can be obtained from the equation defining the elliptic boundary, and read
\begin{align}
 c(z)&=-\frac BA z,\qquad
 h(z)=\frac{\sqrt{A-(AC-B^2)z^2}}{A},
 \label{eq:slices}
\end{align}
respectively. The maximum longitudinal extent of the medium is then determined by the condition $h(z_{\max})=0$, yielding
\begin{align}\label{eq:max}
    z_{\max}&=\sqrt{\frac{A}{AC-B^2}}
 =\sqrt{b^2\cos^2\phi+a^2\sin^2\phi}.
\end{align}
On the other hand, a parton propagating from the center of the ellipse along a straight trajectory in the $z$ direction, i.e.\ with $\bm x=\bm 0$, would cross the boundary of the medium at
\begin{align}\label{eq:lengths}
    L(\phi)=\frac1{\sqrt C}=\frac{ab}{\sqrt{b^2\sin^2\phi+a^2\cos^2\phi}},
\end{align}
which defines the geometric path length for a given 
orientation $\phi$ of the trajectory relative to the 
principal axes of the ellipse.

\section{Boundary corrections to transverse momentum broadening}\label{sec:distribution}

In this Section, we compute the transverse momentum distribution of the parton in the elliptic medium introduced in Subsection~\ref{sec:geometry}. In Subsection~\ref{sec:first-order}, we derive the first-order boundary correction around a homogeneous brick with the same path length. In Subsection~\ref{sec:transmomnum}, we assess its accuracy by comparing the marginal distributions in the azimuthal plane and along the beam axis with the full numerical solution of the density-matrix evolution, before using the first-order result to compute the jet transport coefficients in Section~\ref{sec:pheno}.

\subsection{First-order correction to the transverse momentum distribution}
\label{sec:first-order}
For the elliptic medium introduced in Section~\ref{sec:setup}, the interaction kernel depends on the average transverse coordinate $\bm b$ through the density profile, preventing a straightforward analytical solution of Eq.~\eqref{eq:rb-evolution}. However, the boundary only aﬀects the quark when it lies within a distance of the order of the screening length, or of the spatial extent of its wave packet, from the edge of the medium. Elsewhere, the quark eﬀectively propagates through a transversely infinite medium. Motivated by this observation, we assume that boundary effects can be treated as a perturbation around the brick solution with the same geometric path length $L=L(\phi)$, given in Eq.~\eqref{eq:lengths}. 

We thus start by solving Eq.~\eqref{eq:rb-evolution} for a transversely infinite brick, for which the density profile reads $\rho_{\rm br}(\bm x,z)=\rho_0\,\Theta(L-z)$. Due to translation invariance, the kernel Eq.~\eqref{eq:kernel}  becomes independent of $\bm b$ and reduces to
\begin{align}\label{eq:K-brick}
    \K_{\rm br}(\bm r,z)=-n_0 \left[1-\mu rK_1(\mu r)\right]\Theta(L-z)\,,
\end{align}
where $n_0=C_Fg^4\rho_0/(8N_c\pi\mu^2)$, and $K_1$ is the modified Bessel function of the second kind. For later convenience, we define the dimensionless brick dipole potential $H(r)\equiv 1-\mu rK_1(\mu r)$ and denote by $\chi=n_0L$ the corresponding opacity of the brick. With this simplification of the kernel, the evolution equation of the reduced density matrix in mixed representation reduces to 
\begin{equation}
 \left(\partial_z+\frac{\bm q}{E}\cdot\nabla_{\bm r}\right)\tilde\varrho_{\rm br}(\bm r,\bm q,z)
 =-n_0H(r)\Theta(L-z)\,\tilde\varrho_{\rm br}(\bm r,\bm q,z),
 \label{eq:brick-mode}
\end{equation}
where it is immediate to see that each Fourier mode $\bm q$ evolves independently. Along the characteristic curves $\bm r(t)=\bm r-\bm q(z-t)/E$, the left-hand side becomes a total derivative, and Eq.~\eqref{eq:brick-mode} can be integrated exactly using the initial Gaussian condition given below Eq.~\eqref{eq:rb-evolution},
\begin{equation}
 \tilde\varrho_{\rm br}(\bm r,\bm q,z)=\exp\left[-\frac{\omega^2}{2}\left|\bm r-\frac{\bm qz}{E}\right|^2
 -\frac{q^2}{8\omega^2}-n_0\int_0^{\min(z,L)}\dd t\,
 H\!\left(\left|\bm r-\frac{\bm q}{E}(z-t)\right|\right)\right].
 \label{eq:brick-solution}
\end{equation}

Since only the $\bm q=\bm 0$ mode contributes to the final  distribution, as follows from Eq.~\eqref{eq:probability-mixed},  the azimuthal integration can be performed explicitly, yielding the transverse momentum distribution in the brick
\begin{equation}
    P_{\rm br}(p)=\frac{1}{2\pi}\int_0^\infty\dd r\,r
    J_0(pr)\,e^{-\omega^2r^2/2-\chi H(r)}.
    \label{eq:brick-distribution}
\end{equation}
This expression corresponds to the well-known momentum broadening probability in a homogeneous medium~\cite{Barata:2020rdn}, convolved with the initial Gaussian momentum distribution.

Transverse inhomogeneities of the medium have previously been studied through gradient expansions around the homogeneous case~\cite{Sadofyev:2021ohn,Barata:2022krd,Barata:2023qds,Kuzmin:2023hko}. However, such expansions break down in the presence of a sharp transverse boundary, where the medium density is discontinuous. We therefore adopt a different strategy, decomposing the kernel as $\K = \K_{\rm br} + \delta\K$, with $\delta\K$ encoding the  full geometric profile of the medium relative to the transversely infinite brick. We then treat the brick evolution exactly and the geometric corrections perturbatively through a Dyson series.\footnote{The validity of this perturbative expansion is discussed at the end of this Subsection, and validated against the unexpanded numerical result in Subsection~\ref{sec:transmomnum}.} Let us denote by $S^{(2)}_{\rm br}$ the density matrix propagator in the brick, obtained by solving Eq.~\eqref{eq:S-evolution} with the kernel given in Eq.~\eqref{eq:K-brick}. The full evolution of the density matrix satisfies an exact Dyson integral equation. Truncating this equation at first order in $\delta\K$, we obtain the density matrix in the mixed representation,
\begin{align}
 \tilde{\varrho}(\bm r,\bm q =\bm 0,z_{\rm out})={}&
 \tilde{\varrho}_{\rm br}(\bm r,\bm q = \bm 0,z_{\rm out})
 +\int_0^{z_{\rm out}}\dd z \int_{\bm b}
 \int_{\bm r',\bm b',\bm r_i,\bm b_i}
 S^{(2)}_{\rm br}(\bm r,\bm b,z_{\rm out};\bm r',\bm b',z)
 \notag\\*
 &\times\delta\K(\bm r',b_1',z)\,
 S^{(2)}_{\rm br}(\bm r',\bm b',z;\bm r_i,\bm b_i,0)\,
 \varrho(\bm r_i,\bm b_i,0)+\mathcal O(\delta\K^2),
 \label{eq:dyson}
\end{align}
where we have exploited the fact that only the $\bm q=\bm 0$ component of the final density matrix enters the transverse momentum distribution. Note that this is not an expansion in the number of scatterings, since each brick propagator resums interactions with the medium to all orders.

Convolving the second propagator with the initial density matrix yields the brick solution $\varrho_{\rm br}(\bm r',\bm b',z)$, whose Fourier modes are given in Eq.~\eqref{eq:brick-solution}. Since $\delta\K$ depends on $b_1$, different $q_1$ modes are coupled, and the calculation of the boundary correction requires the brick solution at arbitrary $q_1$, rather than only at $\bm q=\bm 0$, as anticipated above. The integral over the final average transverse coordinate selects the $\bm q=\bm 0$ mode of the first brick propagator, yielding, for $z_{\rm out}\geq L$,
\begin{equation}
 \int_{\bm b}S^{(2)}_{\rm br}(\bm r,\bm b,z_{\rm out};\bm r',\bm b',z)
 =\delta^{(2)}(\bm r-\bm r')\,e^{-n_0H(r)(L-z)\Theta(L-z)}.
 \label{eq:attenuation}
\end{equation}
For notational convenience, we denote the exponential attenuation factor in Eq.~\eqref{eq:attenuation} by $A_{\rm br}(r,z)$ in what follows. At this point, the only remaining transverse coordinate integration is over $\bm b'$, which enters both $\delta\K$ and the brick-evolved density matrix. Expressing the latter in terms of its Fourier modes, we can write
\begin{align}
 \tilde{\varrho}(\bm r,\bm0,z_{\rm out})={}&\tilde{\varrho}_{\rm br}(\bm r, \bm 0,z_{\rm out})
 +\int_0^{z_{\rm out}}\dd z \int_{\bm b',\bm q} A_{\rm br}(r,z) e^{i \bm q \cdot \bm b'}\delta\K(\bm r,b_1',z)\,
 \tilde{\varrho}_{\rm br}(\bm r,\bm q,z).
 \label{eq:dyson - simplified}
\end{align}
Since $\delta\K$ does not depend on $b_2'$, integrating over this coordinate sets $q_2=0$, and we denote the remaining Fourier momentum by $\bm Q=(q,0)$, where the component $q$ takes both signs. 

To perform the transform of the kernel perturbation with respect to $b_1$, we exploit the fact that the only dependence on the averaged transverse position $\bm b$ of the kernel is through the density. This allows for a separation into the Fourier transforms of the medium slice and of the squared difference between the two potentials, with the overall normalization absorbed into $n_0$. The brick subtraction term of $\delta\K$ does not depend on $b_1$, so its Fourier transform is proportional to $\delta(q)$. With this, the correction to the kernel containing the information about the boundary of the medium reduces to
\begin{equation}
 \int\dd b_1\,e^{\ii qb_1}\,\delta\K(\bm r,b_1,z)
 =-n_0\,\tilde\eta(q,z)\,D(\bm r,q)+2\pi n_0H(r)\Theta(L-z)\,\delta(q).
 \label{eq:deltaK-fourier}
\end{equation}
The geometric factor in the latter expression is given by the Fourier transform of the step function $\eta$, which defines the transverse extent of the medium at longitudinal position $z$, and reads
\begin{equation}
 \tilde\eta(q,z)=\Theta(z_{\rm max}-z)\int_{c(z)-h(z)}^{c(z)+h(z)}\dd x_1\,e^{\ii qx_1}= \Theta(z_{\rm max}-z)e^{\ii qc(z)}\,\frac{2\sin[qh(z)]}{q}.
 \label{eq:eta-transform}
\end{equation}
The dipole potential, given by the squared difference of the potentials in Eq.~\eqref{eq:kernel}, is integrated over $\bm x$, reading 
\begin{equation}
 D(\bm r,q)=\frac{\mu^2}{2\pi}\int_{\bm x}e^{-\ii qx_1}
 \left[K_0\!\left(\mu\left|\bm x-\frac{\bm r}{2}\right|\right)
 -K_0\!\left(\mu\left|\bm x+\frac{\bm r}{2}\right|\right)\right]^2,
 \label{eq:D-coordinate}
\end{equation}
where the transverse integral can be reduced to a single parametric integral. To do so, we expand the squared difference, express each potential in momentum space using Eq.~\eqref{eq:gw}, and combine the two propagator denominators in each term by introducing a Feynman parameter $t$. All transverse integrals can then be performed analytically, obtaining
\begin{equation}
 D(\bm r,q)=\int_0^1\dd t\left[\frac{\mu^2}{M_t^2}\cos\frac{qr_1}{2}
 -\frac{\mu^2r}{M_t}K_1(M_tr)\cos\!\left[\left(t-\tfrac12\right)qr_1\right]\right],
 \label{eq:D}
\end{equation}
where we have defined $M_t^2=\mu^2+t(1-t)q^2$. As expected, 
in the limit $q\to 0$, the dipole potential reduces to the 
homogeneous brick result $D(\bm r,0)=H(r)$ entering 
Eq.~\eqref{eq:K-brick}.

We can now collect all the contributions. The brick subtraction in Eq.~\eqref{eq:deltaK-fourier} sets $q=0$, so that the brick density matrix propagators before and after the insertion combine into $\tilde\varrho_{\rm br}(\bm r,\bm 0,z_{\rm out})$, independently of the insertion point, and the longitudinal integral simply gives a factor $L$. Thus, the density matrix becomes
\begin{align}
 \tilde\varrho(\bm r,\bm 0,z_{\rm out})={}&\tilde\varrho_{\rm br}(\bm r,\bm 0,z_{\rm out})
 \left[1+\chi H(r)\right]\notag\\*
 &-n_0\int_0^{z_{\max}}\dd z\,A_{\rm br}(r,z)\int_q\tilde\eta(q,z)\,D(\bm r,q)\,
 \tilde\varrho_{\rm br}(\bm r,\bm Q,z).
 \label{eq:main-density}
\end{align}
This constitutes our main result for the final transverse momentum distribution to first order in the geometric perturbation and holds for any observation point beyond the medium, $z_{\rm out}\geq z_{\max}$. For $z_{\rm out}<z_{\max}$, the upper limit of the longitudinal integral is replaced by $z_{\rm out}$, while $L$ is replaced by $\min(z_{\rm out},L)$ in the brick and subtraction terms, as well as in $A_{\rm br}$.

To illustrate the recovery of the brick solution, we set $\phi=0$ and take the limit $a\to\infty$ at fixed $b=L$, such that $c(z)=0$, $z_{\max}=L$, and $h(z)\to\infty$ for $0\leq z<L$. In this limit, the integration domain in Eq.~\eqref{eq:eta-transform} extends over the entire real line, yielding
\begin{equation}
 \tilde\eta(q,z)\longrightarrow2\pi\delta(q)\,\Theta(L-z).
 \label{eq:brick-limit}
\end{equation}
The delta function sets $q=0$ in the second term of Eq.~\eqref{eq:main-density}, for which $D(\bm r,0)=H(r)$ and the brick factors combine as in the subtraction term. The longitudinal integration then yields $-\chi H(r)\tilde\varrho_{\rm br}(\bm r,\bm 0,z_{\rm out})$, which exactly cancels the brick subtraction term, thus recovering the brick distribution in Eq.~\eqref{eq:brick-distribution}.

The accuracy of the first-order truncation used to derive Eq.~\eqref{eq:main-density} depends on the extent to which the quark probes regions where the elliptic medium departs from the reference brick. This sensitivity is governed by the transverse extent of the evolving wave packet and the finite interaction range $1/\mu$. For a tilted ellipse, the correction also receives contributions from the region $L<z<z_{\max}$, where scattering centers remain present away from the quark's initial trajectory. In the multiple-scattering regime, where the bulk of the momentum distribution is sensitive to transverse separations for which $\chi H(r)\sim1$, the relative size of the correction can be parametrically estimated by the fraction of the opacity accumulated in these regions. The first-order truncation is thus expected to be reliable when this fraction is small. We assess its accuracy quantitatively in Subsection~\ref{sec:transmomnum} by comparing with the numerical solution of the full evolution equation. We have also verified that the resulting momentum distribution remains positive for all configurations considered in this work.

\subsection{Comparison between the brick, its first-order geometry correction and the full numerical results}
\label{sec:transmomnum}

In this Subsection, we compare the transverse momentum distribution obtained from the first-order result Eq.~\eqref{eq:main-density}, with the brick distribution Eq.~\eqref{eq:brick-distribution}, and the numerical solution of the full evolution equation Eq.~\eqref{eq:rb-evolution}, obtained as described in Appendix~\ref{sec:appdensnum}. For illustration, we show the one-dimensional marginals
\begin{equation}
 P_1(p_1)=\int\dd p_2\,P(\bm p),\qquad
 P_2(p_2)=\int\dd p_1\,P(\bm p).
 \label{eq:app-marginals}
\end{equation}
In the brick, the distribution is isotropic and independent of the parton energy, so that $P_{1,\rm br}=P_{2,\rm br}$. The medium geometry enters only through the orientation-dependent path length $L(\phi)$, given in Eq.~\eqref{eq:lengths}. In the following, we consider an ellipse with semiaxes $a=3.5$~fm and $b=1.5$~fm, corresponding to an eccentricity $e=\sqrt{1-b^2/a^2}\simeq0.9$ and an effective radius $R=\sqrt{ab}\simeq2.3$~fm. We set the screening mass to $\mu=0.5$~GeV and the width of the initial momentum distribution to $\omega=0.5$~GeV. We consider a quark probe, and set the bare broadening coefficient to $\qhat_0\equiv\mu^2n_0=0.65$~GeV$^2$/fm. With this choice of parameters, the mean free path $\lambda=1/n_0$ equals the screening length, $\lambda\mu=\mu/n_0\simeq1$, so that the condition $\Delta z\,\mu\gg1$ for independent scatterings is only marginally satisfied. The dependence on these parameters is further explored in Appendix~\ref{sec:parameter-scan}.

\begin{figure}[t!]
 \centering
 \includegraphics[width=0.49\textwidth]{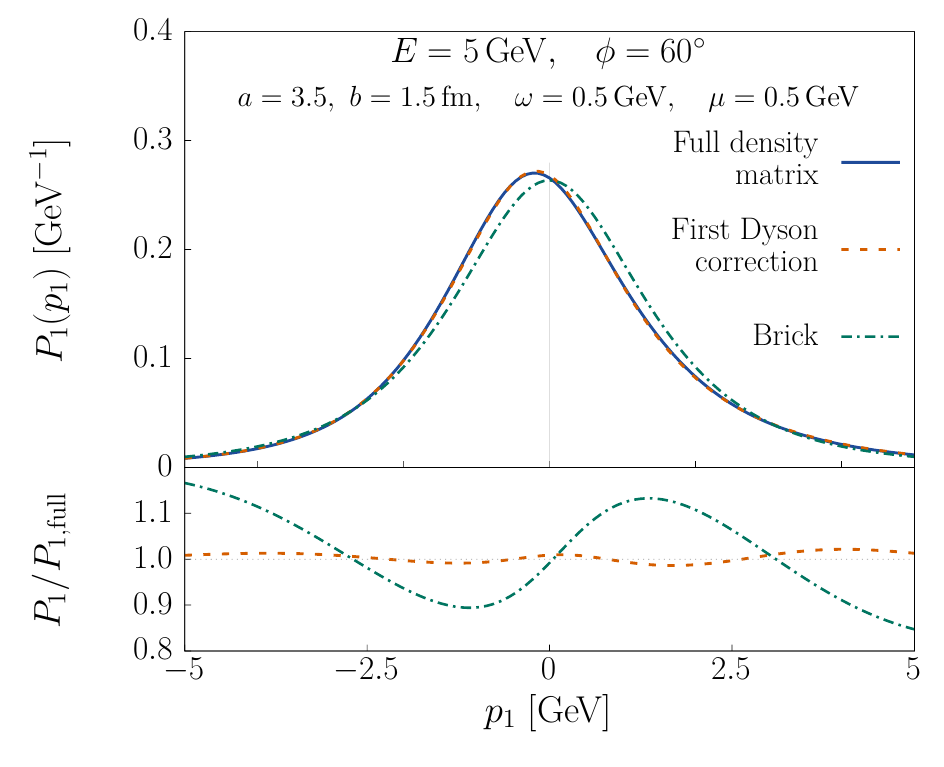}
 \includegraphics[width=0.49\textwidth]
 {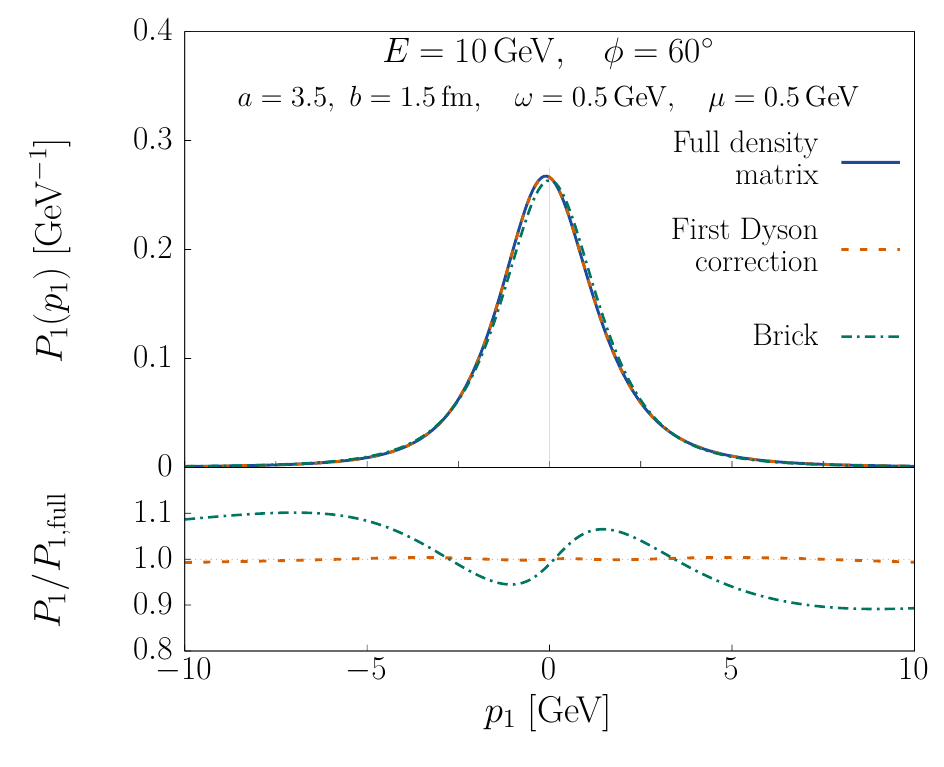}
 \includegraphics[width=0.49\textwidth]{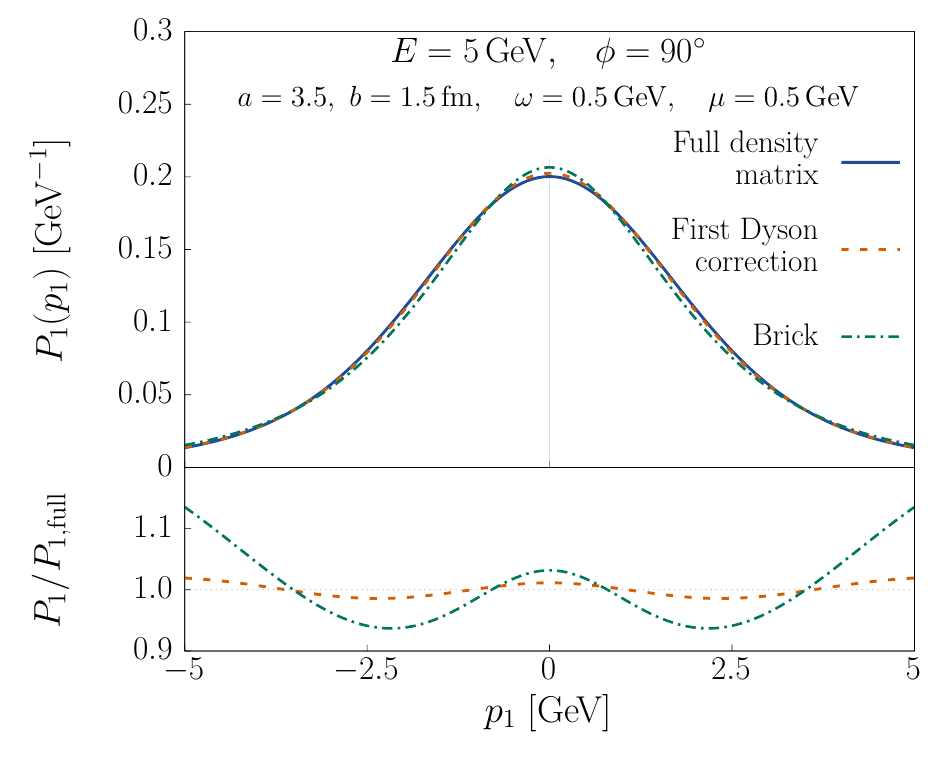}
 \includegraphics[width=0.49\textwidth]
 {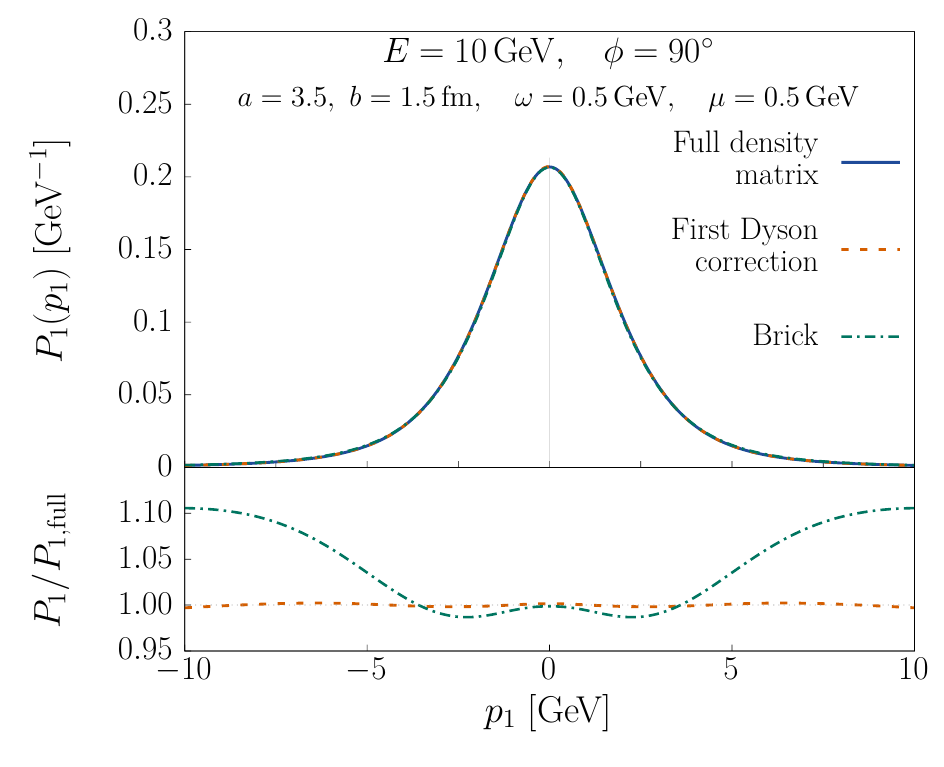}
 \caption{Marginal transverse momentum distribution $P_1(p_1)$ along the direction perpendicular to the beam axis, for $E=5$~GeV (left) and $E=10$~GeV (right), in an elliptic medium with $e=0.9$ and $R=2.3$~fm, for orientations $\phi=60^\circ$ (top) and $\phi=90^\circ$ (bottom). We show the full numerical solution (solid blue), the first-order result (dashed orange), and the brick distribution (dash-dotted green). The lower panels show the ratios to the full numerical solution.}
 \label{fig:momdistp1}
\end{figure}

Figure~\ref{fig:momdistp1} shows $P_1$ for $\phi=60^\circ$ and $\phi=90^\circ$, the latter corresponding to propagation along the long axis.  At $\phi=60^\circ$, the tilted boundary makes $P_1$ asymmetric, with its core enhanced towards negative $p_1$, i.e.\ away from the long axis. This asymmetry reflects a skewness of the transverse momentum distribution rather than a net deflection of the parton. Indeed, as shown in Subsection~\ref{sec:moments}, $\langle \bm p\rangle=\bm 0$ to all orders in $\delta\K$. The odd component of the distribution is absent in the brick and vanishes in the eikonal limit, in which the transverse motion of the parton is frozen. At $\phi=90^\circ$, instead, $P_1$ is even by reflection symmetry, and the longer path length, $L=3.5$~fm compared with $L\simeq2.4$~fm at $\phi=60^\circ$, leads to a broader distribution. Nevertheless, the deviation from the brick remains sizeable, since the parton probes the curvature of the boundary around the exit point. Unlike in the brick, where transverse translational invariance makes the distribution insensitive to the transverse motion of the parton, the full distributions depend on its energy, as finite-energy propagation allows the parton to probe the transverse structure of the medium. Relative to the brick, the full $P_1$ at $\phi=60^\circ$ has a higher peak at both $E=5$~GeV and $E=10$~GeV, with a tail that is suppressed at negative $p_1$ and enhanced at positive $p_1$. At $\phi=90^\circ$, its tails are suppressed at both energies, while at $E=5$~GeV it also has a slightly lower peak and enhanced shoulders. While the brick distribution deviates substantially from the full solution, the first-order result reproduces it within about $2\%$ at $E=5$~GeV and less than $1\%$ at $E=10$~GeV over the displayed range. The transverse motion is already accounted for through the brick propagators, and the remaining deviations arise from higher orders in $\delta\K$, whose contributions are expected to be larger at lower energies, where the parton probes the transverse structure of the medium over larger distances. At $E=5$~GeV, however, the widths of the distributions are a sizeable fraction of $E$, approaching the limits of validity of the collinear approximation, $|\bm p|\ll E$.

\begin{figure}[t!]
 \centering
 \includegraphics[width=0.49\textwidth]{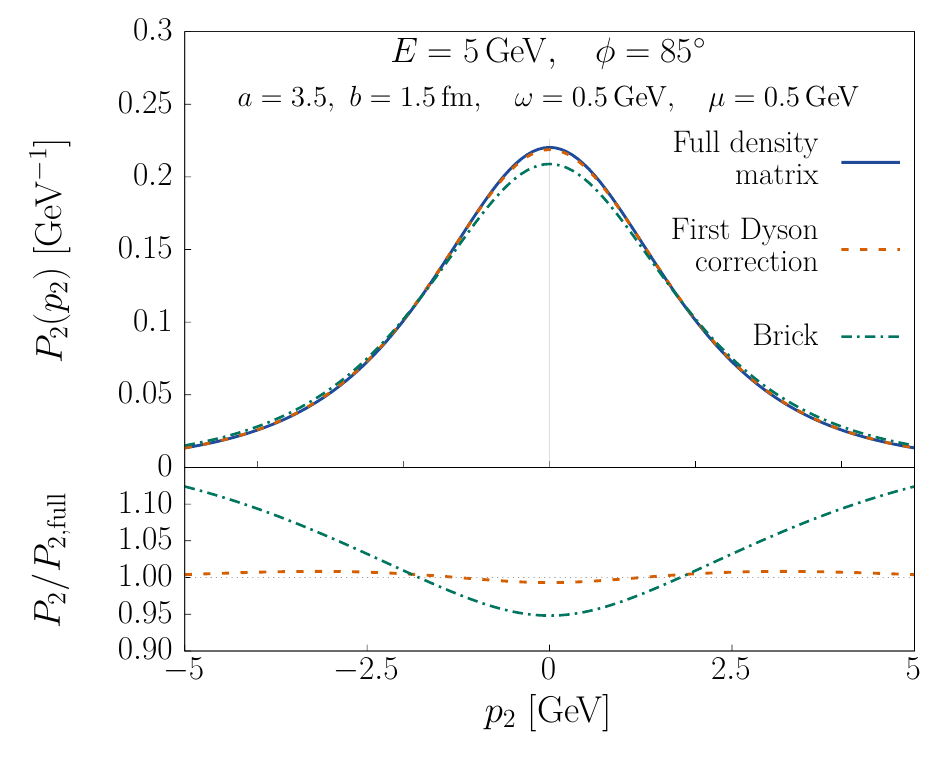}
 \includegraphics[width=0.49\textwidth]
 {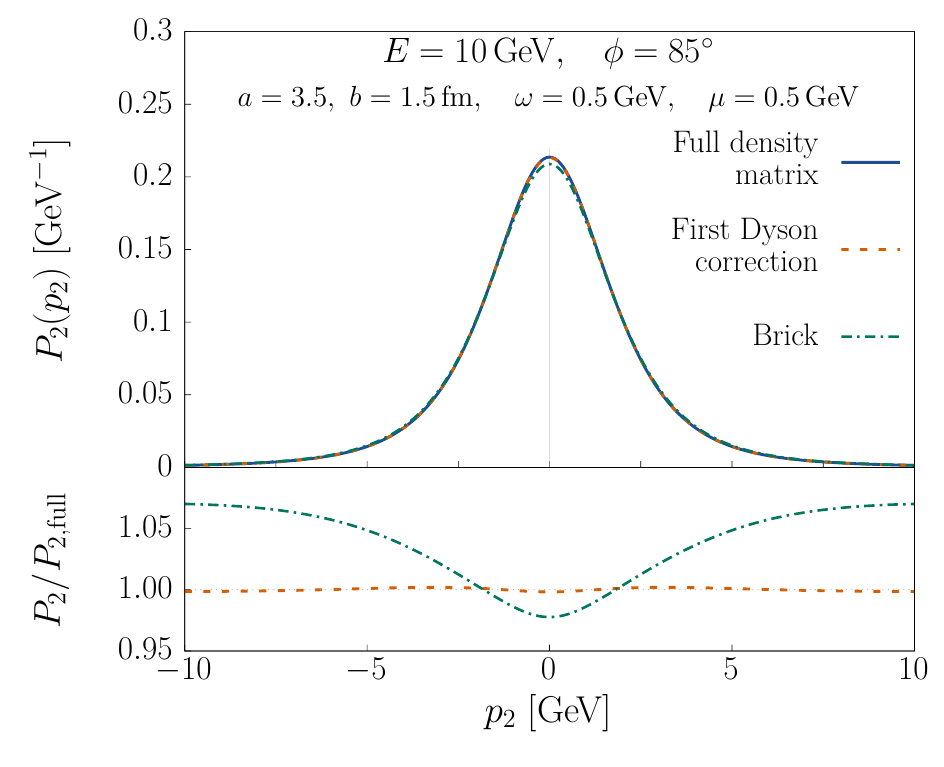}
 \caption{Marginal distribution $P_2(p_2)$ along the beam direction for $E=5$~GeV (left) and $E=10$~GeV (right), with $\phi=85^\circ$. We show the full numerical solution (solid blue), the first-order result (dashed orange), and the brick distribution (dash-dotted green).}
 \label{fig:momdistp2}
\end{figure}

Figure~\ref{fig:momdistp2} shows the marginal distribution $P_2$ along the beam direction, which is even in $p_2$ for any orientation owing to the reflection symmetry of the medium along $x_2$. Despite this symmetry, the distribution deviates from the brick result, since the finite extent of the medium along $x_1$ also affects momentum broadening along $x_2$. The full $P_2$ exhibits a higher peak and suppressed tails relative to the brick, with the first-order result capturing most of these modifications.

These comparisons test the validity of the perturbative treatment of boundary effects adopted in this work, within the collinear approximation underlying the evolution equation, Eq.~\eqref{eq:evolution}. As shown in Appendix~\ref{sec:parameter-scan}, increasing the screening mass $\mu$ reduces the deviations from the brick, both because the shorter interaction range makes the parton sensitive to the boundaries over a smaller fraction of its path, and because, at fixed $\qhat_0$, the mean free path grows. As expected, the accuracy of the first-order result decreases when the parton probes the boundaries over a larger fraction of its path, as occurs in smaller media or when transverse spreading becomes significant. The largest deviation from the full solution, of about $12\%$, is found for a fairly small ellipse with $R\sim 0.66$ fm at $E=5$~GeV, with $\mu=0.3$~GeV and $\omega=0.5$~GeV.

\section{Leading moments of the distribution and the jet quenching parameter}
\label{sec:pheno}

In this Section, we characterize the transverse momentum distribution derived in Section~\ref{sec:distribution} in terms of its moments. While even moments characterize the magnitude and anisotropy of momentum broadening, odd moments provide access to medium-induced asymmetries, as previously discussed in the context of inhomogeneous matter in Refs.~\cite{Sadofyev:2021ohn,Fu:2022idl,Barata:2022krd,Andres:2022ndd,Kuzmin:2023hko}. In Subsection~\ref{sec:moments}, we demonstrate that the mean transverse momentum vanishes and compute the second moments, which are used to define the directional jet quenching parameters in Subsection~\ref{sec:qhat}. We then investigate the asymmetry of the distribution through its third moment in Subsection~\ref{sec:third}, before discussing the large-energy behavior of our results in Subsection~\ref{sec:energy}.

\subsection{First and second moments of the transverse momentum distribution}
\label{sec:moments}

Rewriting the momentum factors in Eq.~\eqref{eq:probability-mixed} as derivatives of the Fourier phase and integrating by parts, the $m$-th moment of the transverse momentum distribution reads
\begin{equation}
 \langle p_{i_1}\cdots p_{i_m}\rangle(z_{\rm out})
 \equiv\int\dd^2\bm p\,p_{i_1}\cdots p_{i_m}P(\bm p,z_{\rm out})
 =(-\ii)^m\left.\partial_{r_{i_1}}\cdots\partial_{r_{i_m}}
 \tilde\varrho(\bm r,\bm 0,z_{\rm out})\right|_{\bm r=\bm 0}.
 \label{eq:moments}
\end{equation}
The moments are thus determined by the behavior of the density matrix at small transverse separations. The brick and generalized dipole potentials, $H$ and $D$, vanish at $\bm r=\bm 0$, together with their first derivatives with respect to $r_i$. Consequently, only terms in which at least two derivatives act on these potentials contribute to the geometric correction in Eq.~\eqref{eq:main-density}.

Before evaluating these contributions, let us show that the mean transverse momentum is conserved to all orders in $\delta\K$. Integrating Eq.~\eqref{eq:rb-evolution} over $\bm b$, the kinetic term vanishes upon integration by parts, yielding the exact relation
\begin{equation}
 \partial_z\tilde\varrho(\bm r,\bm 0,z)
 =\int_{\bm b}\K(\bm r,\bm b,z)\,\varrho(\bm r,\bm b,z).
 \label{eq:zero-mode-evolution}
\end{equation}
Since the kernel and its first derivatives vanish at $\bm r=\bm 0$, it follows from Eq.~\eqref{eq:moments} that the first moments are independent of $z$. The initial mean transverse momentum is therefore conserved throughout the propagation, irrespective of the medium geometry. For our initial Gaussian distribution, this implies
\begin{equation}
 \langle p_1\rangle(z_{\rm out})
 =\langle p_2\rangle(z_{\rm out})=0.
 \label{eq:mean}
\end{equation}
Hence, the parton experiences no net transverse deflection, even when the medium is asymmetric with respect to its initial trajectory.

The second moments exhibit the well-known logarithmic ultraviolet divergence associated with the Coulomb tail of the screened potential~\cite{Baier:1996sk,Barata:2020rdn,Barata:2022krd}. We regulate this divergence by imposing a cutoff $\Lambda$ on the momentum transfer at the level of the individual scattering potentials, $v(\bm k)\to v(\bm k)\Theta(\Lambda-|\bm k|)$, leaving the value of $\Lambda$ unspecified for now. To implement this prescription, we express the dipole potential in momentum space,
\begin{equation}
 D(\bm r,q)=4\pi\mu^2\int_{\bm k}
 \frac{\cos(\bm Q\cdot\bm r/2)-\cos[(\bm k-\bm Q/2)\cdot\bm r]}
 {(k^2+\mu^2)(|\bm k-\bm Q|^2+\mu^2)},
 \label{eq:D-momentum}
\end{equation}
where $\bm k$ and $\bm Q-\bm k$ are the momenta carried by the two potentials. The regulated dipole potential $D_\Lambda$ is then obtained by restricting the integration domain to $|\bm k|<\Lambda$ and $|\bm k-\bm Q|<\Lambda$. The regulator preserves the vanishing of the dipole potential and its first derivatives at $\bm r=\bm 0$. For $q=0$, $D_\Lambda$ reduces to the regulated brick potential,
\begin{equation}
 H_\Lambda(r)=2\mu^2\int_0^\Lambda\dd k\,k\,
 \frac{1-J_0(kr)}{(k^2+\mu^2)^2}.
 \label{eq:H-reg}
\end{equation}
We apply this regularization consistently to all medium-dependent factors in Eq.~\eqref{eq:main-density}, denoting the corresponding regulated quantities by a subscript $\Lambda$.

Taking two derivatives of Eq.~\eqref{eq:main-density} at $\bm r=\bm 0$, the medium-induced contribution to the second moments in the brick term is exactly cancelled by the subtraction term, leaving only the initial momentum variance $\omega^2$. In the boundary correction, all terms in which at least one derivative acts on a factor other than $D_\Lambda$ vanish, since $D_\Lambda$ and its first derivatives vanish at $\bm r=\bm 0$. The surviving terms, in which both derivatives act on $D_\Lambda$, generate the numerator $k_i(k_i-Q_i)$ in Eq.~\eqref{eq:D-momentum}. We thus introduce the diagonal components of the momentum-transfer tensor,
\begin{equation}
 \mathcal D_i(q;\Lambda)\equiv
 \left.\partial_{r_i}^2D_\Lambda(\bm r,q)\right|_{\bm r=\bm 0}
 =4\pi\mu^2\int_{\substack{\bm k:\,|\bm k|<\Lambda\\
 |\bm k-\bm Q|<\Lambda}}
 \frac{k_i(k_i-Q_i)}{(k^2+\mu^2)(|\bm k-\bm Q|^2+\mu^2)},
 \label{eq:D-tensor}
\end{equation}
with no sum over $i$, where the integration domain is the intersection of two disks of radius $\Lambda$ centered at $\bm 0$ and $\bm Q$. The mixed derivative $\partial_{r_1}\partial_{r_2}D_\Lambda$ instead generates the numerator $(k_1-q/2)k_2$. Since both the denominator and the integration domain are invariant under $k_2\to-k_2$, the integrand is odd in $k_2$ and the mixed derivative vanishes at the origin.

The remaining factors are evaluated at zero separation, where 
$A_{{\rm br},\Lambda}(0,z)=1$ and Eq.~\eqref{eq:brick-solution} gives
\begin{equation}
 \tilde\varrho_{{\rm br},\Lambda}(\bm 0,\bm Q,z)
 =\exp\left[-\frac{q^2}{8\omega^2}-\frac{\omega^2q^2z^2}{2E^2}
 -n_0\int_{(z-L)\Theta(z-L)}^{z}\dd s\,
 H_\Lambda\!\left(\frac{|q|s}{E}\right)\right].
 \label{eq:rho-zero}
\end{equation}
At $\bm r=\bm 0$, the density matrix is diagonal in transverse position, and Eq.~\eqref{eq:rho-zero} corresponds to the Fourier transform of the transverse position distribution of the parton after propagation through the brick up to $z$. The first two terms in the exponent account for the initial spatial extent of the wave packet and its free transverse spreading, respectively, while the last term describes the additional spreading induced by multiple scatterings. Since both $\mathcal D_i$ and $\tilde\varrho_{{\rm br},\Lambda}(\bm 0,\bm Q,z)$ are even in $q$, only the real part of the phase $e^{\ii qc(z)}$ in the slice factor contributes. We thus obtain, to first order in $\delta\K$,
\begin{align}
 \langle p_i^2\rangle(z_{\rm out})={}&
 \omega^2+n_0\int_0^{\min(z_{\rm out},z_{\max})}\dd z
 \int_q\cos[qc(z)]\,\frac{2\sin[qh(z)]}{q} \mathcal D_i(q;\Lambda)\,
 \tilde\varrho_{{\rm br},\Lambda}(\bm 0,\bm Q,z),
 \label{eq:second}
\end{align}
while the mixed moment vanishes, $\langle p_1p_2\rangle(z_{\rm out})=0$, since the second moments of the initial distribution are proportional to $\delta_{ij}$ and the mixed derivative of $D_\Lambda$ vanishes at the origin. In Eq.~\eqref{eq:second}, $\mathcal D_i$ encodes the momentum transfer along direction $i$, while the slice factor and Eq.~\eqref{eq:rho-zero} determine how the parton samples the medium geometry at each longitudinal position. In the homogeneous limit, the slice factor sets $q=0$, Eq.~\eqref{eq:rho-zero} equals unity, and Eq.~\eqref{eq:second} reduces to
\begin{equation}
 \langle p_i^2\rangle_{\rm br}(z_{\rm out})=\omega^2+n_0\min(z_{\rm out},L)\,\frac{\mu^2}{2}\left[\log\left(1+\frac{\Lambda^2}{\mu^2}\right)
 -\frac{\Lambda^2}{\Lambda^2+\mu^2}\right],
 \label{eq:d0}
\end{equation}
 which is the standard result for the regulated second moment of the transverse momentum distribution in a transversely infinite brick of length $L(\phi)$~\cite{Barata:2020rdn,Barata:2022krd}.

\subsection{Jet quenching parameters and directional broadening}\label{sec:qhat}

The jet quenching parameter $\qhat$ characterizes the rate at which an energetic parton accumulates transverse momentum squared as it propagates through the medium, thus quantifying the growth of the variance of the transverse momentum distribution~\cite{Baier:1996sk,Casalderrey-Solana:2007knd}. Its generalization to a tensor in the transverse plane, $\qhat_{ij}$, allows one to characterize the directional dependence of momentum broadening and has recently been explored in the context of anisotropic and out-of-equilibrium 
QCD matter~\cite{Ipp:2020mjc,Ipp:2020nfu,Avramescu:2023qvv,Boguslavski:2024ezg,Hauksson:2023tze,Barata:2024bqp,Boguslavski:2025ylx,Barata:2025agq,Barata:2025wnp,Danhoni:2026gve,Danhoni:2026wjl,Avramescu:2026fgv}. Since the mean transverse momentum vanishes, we define the jet quenching tensor as the rate of accumulation of the second moments,
\begin{equation}
 \qhat_{ij}(z)=\left.\frac{\partial}{\partial z_{\rm out}}
 \langle p_ip_j\rangle(z_{\rm out})\right|_{z_{\rm out}=z},
 \label{eq:qhat-def}
\end{equation}
where the derivative is taken at fixed medium geometry, in particular at fixed $L(\phi)$. Since $\langle p_1p_2\rangle=0$, the tensor is diagonal, and we denote its components by $\qhat_i\equiv\qhat_{ii}$, with the scalar jet quenching parameter given by the trace, $\qhat=\qhat_1+\qhat_2$. Differentiating Eq.~\eqref{eq:second} with respect to its upper limit yields, for $z>0$,
\begin{equation}
 \qhat_i(z)=n_0\Theta(z_{\max}-z)\int_q\cos[qc(z)]\,\frac{2\sin[qh(z)]}{q}\,
 \mathcal D_i(q;\Lambda)\,\tilde\varrho_{{\rm br},\Lambda}(\bm 0,\bm Q,z).
 \label{eq:qhat-i}
\end{equation}
The directional difference, $\Delta\qhat\equiv\qhat_1-\qhat_2$, follows by replacing $\mathcal D_i$ with $\mathcal D_1-\mathcal D_2$. 

In the homogeneous limit, Eq.~\eqref{eq:qhat-i} gives
\begin{equation}\label{eq:qhat-br}
    \qhat_i^{\rm br}(z)= \Theta(L-z) n_0\frac{\mu^2}{2}\left[\log\left(1+\frac{\Lambda^2}{\mu^2}\right)
 -\frac{\Lambda^2}{\Lambda^2+\mu^2}\right],
\end{equation}
which is identical in both transverse directions and independent of the initial condition and subsequent transverse evolution of the density matrix. In a transversely finite medium, by contrast, the rate of momentum broadening Eq.~\eqref{eq:qhat-i} depends on how the parton samples the transverse structure of the medium. Due to the dependence on the position distribution $\tilde\varrho_{{\rm br},\Lambda}(\bm 0,\bm Q,z)$, $\qhat_i$ becomes sensitive to both the initial width $\omega$ and the preceding transverse dynamics of the parton, and can no longer be interpreted solely as a local property of the matter.

Equation~\eqref{eq:qhat-i} has a simple interpretation in transverse position space. The slice factor is the Fourier transform of the density profile of the medium along $x_1$, while $\tilde\varrho_{{\rm br},\Lambda}(\bm 0,\bm Q,z)$ is that of the transverse position distribution of the quark, given in Eq.~\eqref{eq:rho-zero}. The dependence of the momentum-transfer tensor on $q$ reflects the finite range of the interaction, set by the screening length $1/\mu$. The jet quenching parameters thus measure the density of scattering centers within a distance of order $1/\mu$ from the quark, averaged over its transverse position distribution. This picture explains how the boundaries make the broadening anisotropic. In the brick, the scattering centers surround the quark uniformly, only the mode $q=0$ contributes, and the broadening is isotropic. In the elliptic medium, the density is uniform along $x_2$, but along $x_1$ it is restricted to the slice $c(z)-h(z)<x_1<c(z)+h(z)$, so that modes with $q\neq0$ also contribute. Since $\bm Q$ points along $x_1$, the momentum-transfer tensor differs between the two directions for these modes, and the two directions become inequivalent. This effect is missed by a path-length description, which only rescales the opacity of an isotropic brick. Since the anisotropy only requires the density to vary along $x_1$, $\Delta\qhat$ is generically non-zero wherever the boundaries are resolved, even when the medium is symmetric with respect to the trajectory of the quark, $c(z)=0$, as for propagation along one of the principal axes or for a circular medium.

\subsection{Third moment of the transverse momentum distribution}\label{sec:third}

As shown in Subsection~\ref{sec:transmomnum}, for a tilted ellipse the boundaries make the distribution asymmetric in $p_1$, providing a source of odd moments complementary to flow and transverse gradients~\cite{Sadofyev:2021ohn,Barata:2022krd,Fu:2022idl,Andres:2022ndd,Kuzmin:2023hko}. Since the mean transverse momentum vanishes, this asymmetry first manifests itself in the third moments. Let us then compute $\langle p_i\bm p^2\rangle$.

The brick and subtraction terms in Eq.~\eqref{eq:main-density} are even in $\bm r$ and do not contribute to odd moments. In the boundary correction, $D_\Lambda$ is also even in $\bm r$ and vanishes at the origin, as do the first derivatives of the attenuation factor $A_{{\rm br},\Lambda}$. The only surviving terms thus have two derivatives acting on $D_\Lambda$, producing the momentum-transfer tensor, and one acting on the brick-evolved density matrix. The latter derivative is non-vanishing only along $r_1$, since $\bm Q$ points along $x_1$. Consequently, $\langle p_2\bm p^2\rangle=0$, as required by the reflection symmetry of the medium along $x_2$, while the contributions to $\langle p_1^3\rangle$ and $\langle p_1p_2^2\rangle$ involve the factors $3\mathcal D_1$ and $\mathcal D_2$, respectively.

Applying the chain rule to Eq.~\eqref{eq:brick-solution}, the derivative of $H_\Lambda$ along the characteristics becomes a total derivative in the longitudinal variable, and we obtain
\begin{align}
 \left.\partial_{r_1}\tilde\varrho_{{\rm br},\Lambda}
 (\bm r,\bm Q,z)\right|_{\bm r=\bm 0}
 ={}&\tilde\varrho_{{\rm br},\Lambda}(\bm 0,\bm Q,z)\notag\\*
 &\times\left\{\frac{\omega^2qz}{E}
 +\frac{n_0E}{q}\left[H_\Lambda\!\left(\frac{|q|z}{E}\right)
 -\Theta(z-L)H_\Lambda\!\left(\frac{|q|(z-L)}{E}\right)
 \right]\right\}.
 \label{eq:rho-derivative}
\end{align}
Since the term in braces is odd in $q$, only the odd part of the phase $e^{\ii qc(z)}$ in the slice factor contributes upon integration over $q$. Collecting all the factors, the contracted third moment for $z_{\rm out}\geq z_{\rm max}$ reads
\begin{align}
 \langle p_1\bm p^2\rangle={}&n_0\int_0^{z_{\max}}\dd z
 \int_q\sin[qc(z)]\,\frac{2\sin[qh(z)]}{q}\,
 \big[3\mathcal D_1(q;\Lambda)+\mathcal D_2(q;\Lambda)\big]\,
 \tilde\varrho_{{\rm br},\Lambda}(\bm 0,\bm Q,z)\notag\\*
 &\times\left\{\frac{\omega^2qz}{E}
 +\frac{n_0E}{q}\left[H_\Lambda\!\left(\frac{|q|z}{E}\right)
 -\Theta(z-L)H_\Lambda\!\left(\frac{|q|(z-L)}{E}\right)
 \right]\right\}.
 \label{eq:third}
\end{align}
Unlike the second moments in Eq.~\eqref{eq:second}, the third moment is sensitive to the asymmetric component of the medium slices through $\sin[qc(z)]$. Its emergence also requires transverse motion of the parton, as encoded in the two terms in braces, which arise from its initial transverse momentum and from the momentum acquired through scatterings in the brick, respectively. Both contributions vanish in the eikonal limit, in which the transverse position of the parton remains fixed throughout its propagation.

A non-vanishing odd moment thus requires two ingredients: a medium that is asymmetric with respect to the initial trajectory of the quark, and the transverse motion of the quark. In a tilted ellipse, the centers of the slices are displaced to one side of the trajectory, $c(z)\neq0$. Through its transverse motion, the quark then probes regions with different densities of surrounding scattering centers depending on the direction of its transverse momentum. This correlates the sign of $p_1$ with the amount of broadening and makes the momentum distribution asymmetric without a net transverse deflection. Reversing the tilt changes the sign of $c(z)$, and thus of the moment. For propagation along one of the principal axes, as well as for a circular medium and for the brick, the medium is symmetric and the third moment vanishes, although the finite geometries still allow for anisotropic second moments. The third moment thus carries information on the orientation of the medium with respect to the parton beyond that contained in the jet quenching parameters and, being generated by the transverse motion, it is suppressed at large energy.

\subsection{Large-energy behavior}\label{sec:energy}

The expressions derived above for the moments retain the full energy dependence within the eikonal expansion underlying Eq.~\eqref{eq:evolution}. However, the effects of the medium geometry, the momentum transfer, and the transverse dynamics of the parton remain entangled in the integrals over $z$ and $q$. To better understand the interplay between these effects, we now expand our results in the large-energy limit, accounting also for the energy dependence of the ultraviolet cutoff, which we set to $\Lambda^2=E\mu$ following Ref.~\cite{Barata:2022krd}. We perform the expansion at fixed geometry, $n_0$, $\mu$ and $\omega$. In this regime, the Gaussian factor $e^{-q^2/(8\omega^2)}$ in the brick solution exponentially suppresses large Fourier momenta, such that the relevant values of $q$ are parametrically smaller than $\Lambda$. The energy then enters the moments only through the momentum-transfer tensor, via the cutoff, and through the brick-evolved density matrix and its derivatives evaluated at zero separation. We first expand these two ingredients, and then use them to obtain the second moments, keeping their logarithmic and constant terms, and the third moment, keeping all its terms of order $1/E$, including their logarithmic enhancements.

\subsubsection{Expansion of the momentum-transfer tensor and propagation factors}\label{sec:tensor-asymptotic}

To separate the ultraviolet logarithm in Eq.~\eqref{eq:D-tensor} from its dependence on $q$, we combine the two denominators using a Feynman parameter and shift the integration variable. The integration domain then becomes the intersection of two disks whose centers are displaced from the origin by distances of order $|q|$. Replacing this domain by a single disk of radius $\Lambda$ centered at the origin modifies only a region of area of order $\Lambda|q|$ near the cutoff. Since the integrand scales as $\Lambda^{-2}$ in this region, the resulting correction is of order $\mu^2|q|/\Lambda$ and can be neglected at the accuracy of our large-energy expansion. The remaining momentum integral can then be performed analytically. Its ultraviolet behavior is independent of $q$, allowing us to isolate the logarithmic contribution in the $q=0$ term, $\mathcal D_i(0;\Lambda)=\frac{\mu^2}{2}\big[\log(1+\Lambda^2/\mu^2)-\Lambda^2/(\Lambda^2+\mu^2)\big]$, which enters Eq.~\eqref{eq:d0}, while the $q$-dependent difference is ultraviolet finite and can be evaluated with $\Lambda\to\infty$. Doing this, one obtains
\begin{equation}
 \mathcal D_i(q;\Lambda)=\frac{\mu^2}{2}\ell_E-\mu^2F_i(x)
 +\mathcal O(E^{-1/2}),
 \label{eq:tensor-energy}
\end{equation}
where $\ell_E\equiv\log(E/\mu)-1$, and
\begin{equation}
 F_1(x)=\frac{x\arsinh x}{\sqrt{1+x^2}},\qquad
 F_2(x)=\frac{\sqrt{1+x^2}}{x}\arsinh x-1,
 \label{eq:F}
\end{equation}
with $x=|q|/(2\mu)$. At this order, the energy dependence is entirely contained in the first term, which is common to both transverse directions, reflecting the isotropy of the ultraviolet contribution. The functions $F_i$ encode the finite $q$-dependent contributions to the momentum-transfer tensor and vanish in the homogeneous limit, $q=0$. Since $F_1(x)-F_2(x)=1-\arsinh x/(x\sqrt{1+x^2})\geq0$, we have $\mathcal D_1\leq\mathcal D_2$ at this order. Hence, while both components receive the same logarithmic enhancement with energy, their difference is ultraviolet finite and independent of the parton energy at this order.

In Eq.~\eqref{eq:rho-zero}, the regulated brick dipole potential is evaluated at the separation $|q|s/E$, which becomes small at high energy. At small separations compared to $1/\Lambda$, $H_\Lambda$ is quadratic in its argument, with a coefficient proportional to $\ell_E$, so that both terms in the exponent accounting for the transverse motion are suppressed by $1/E^2$, up to a logarithmic enhancement, and
\begin{equation}
 \tilde\varrho_{{\rm br},\Lambda}(\bm 0,\bm Q,z)
 =e^{-q^2/(8\omega^2)}\left[1+\mathcal O\!\left(\frac{\log(E/\mu)}{E^2}\right)\right].
 \label{eq:rho-energy}
\end{equation}
At large energy, the position distribution of the quark thus reduces to that of the initial wave packet, and the corrections due to its transverse motion are beyond the accuracy retained for the second moments. For the third moment, instead, the leading contribution is itself generated by the transverse motion, through Eq.~\eqref{eq:rho-derivative}, which must therefore be expanded explicitly.

\subsubsection{Second moments and directional jet quenching parameters}

Replacing the propagation factor by the initial Gaussian, the leading logarithmic contribution to the jet quenching parameters involves the following integral over the slice factor, which can be performed analytically,
\begin{align}
 W(z)&\equiv\int_q\cos[qc(z)]\,\frac{2\sin[qh(z)]}{q}\,
 e^{-q^2/(8\omega^2)}\notag\\*
 &=\frac12\Big\{\erf\big[\sqrt2\omega(c(z)+h(z))\big]
 -\erf\big[\sqrt2\omega(c(z)-h(z))\big]\Big\},
 \label{eq:W}
\end{align}
where $\erf$ is the error function. The function $W(z)$ corresponds to the integral of the initial transverse position distribution of the parton, $\sqrt{2/\pi}\,\omega\,e^{-2\omega^2b_1^2}$, over the medium slice at $z$, and thus represents the probability of finding the parton inside the medium at that longitudinal position in the eikonal limit. In terms of this function, inserting Eqs.~\eqref{eq:tensor-energy} and~\eqref{eq:rho-energy} into Eq.~\eqref{eq:qhat-i}, we obtain
\begin{align}
 \qhat_i(z)={}&n_0\mu^2\,\Theta(z_{\max}-z)
 \bigg\{\frac{\ell_E}{2}W(z)
 -\int_q\cos[qc(z)]\,\frac{2\sin[qh(z)]}{q}\,
 e^{-q^2/(8\omega^2)}F_i(x)\bigg\},
 \label{eq:qhat-i-energy}
\end{align}
up to corrections of order $E^{-1/2}$. The leading logarithmic term originates from interactions with scattering centers at short transverse distances and is therefore isotropic. Its sensitivity to the medium geometry enters through $W(z)$, which accounts for the width and displacement of the medium slices as resolved by the finite transverse extent of the wave packet, rather than solely through whether the initial trajectory $x_1=0$ lies inside the medium. In particular, $\qhat_i$ can remain non-zero for $L<z<z_{\max}$, where the brick result vanishes. In contrast, the terms involving $F_i$, which vanish at $q=0$, encode the sensitivity of momentum broadening to the transverse structure of the medium arising from the finite range of the interaction. They are the only source of anisotropy at this order, yielding the directional difference
\begin{equation}
 \Delta\qhat(z)=-n_0\mu^2\,\Theta(z_{\max}-z)
 \int_q\cos[qc(z)]\,\frac{2\sin[qh(z)]}{q}\,
 e^{-q^2/(8\omega^2)}
 \left[1-\frac{\arsinh x}{x\sqrt{1+x^2}}\right].
 \label{eq:delta-energy}
\end{equation}
Consequently, while the individual second moments grow logarithmically with energy, their difference, $\langle p_1^2\rangle-\langle p_2^2\rangle=\int_0^{z_{\max}}\dd z\,\Delta\qhat(z)$, approaches a finite, energy-independent value determined by the density of scattering centers, the medium geometry, the screening mass and the initial width of the wave packet.

\begin{figure}[t!]
 \centering
 \includegraphics[width=0.49\textwidth]{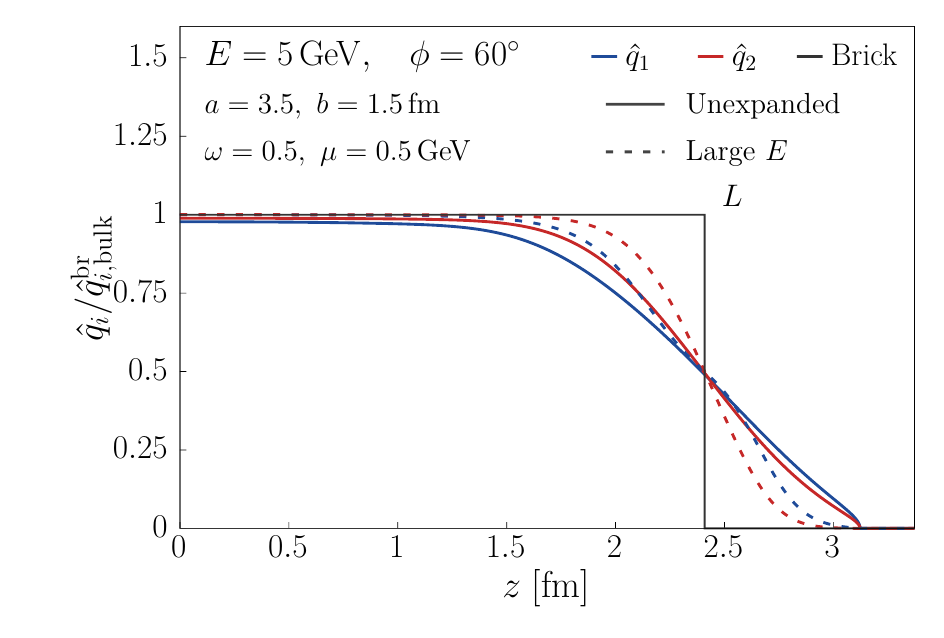}
 \includegraphics[width=0.49\textwidth]{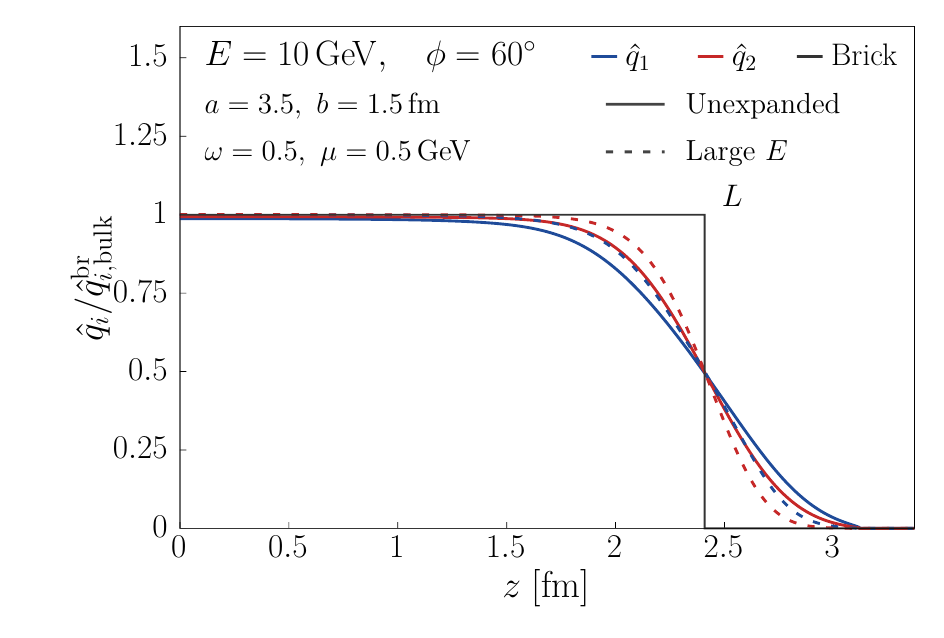}
 \includegraphics[width=0.49\textwidth]{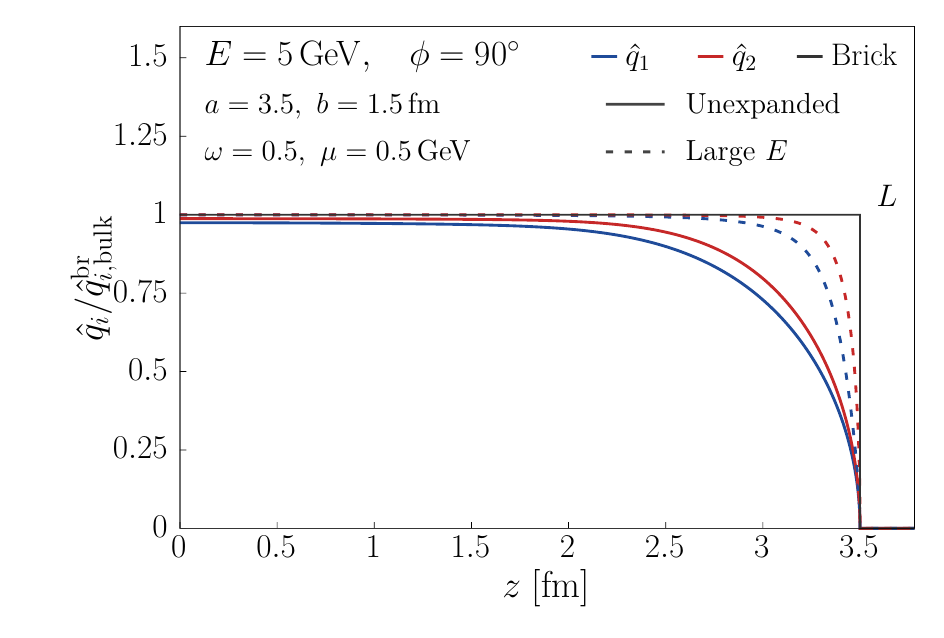}
 \includegraphics[width=0.49\textwidth]{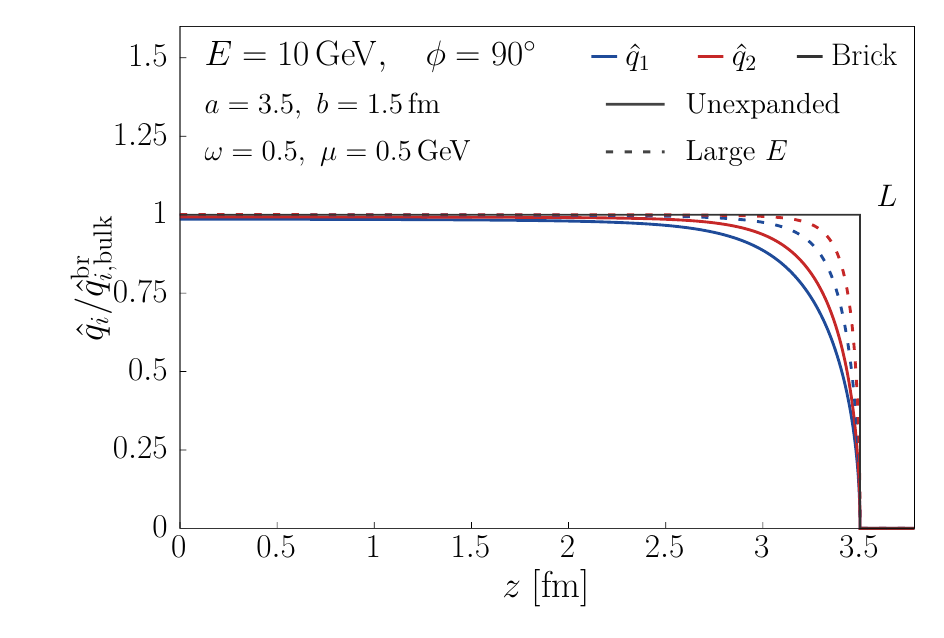}
 \caption{Directional jet quenching parameters $\qhat_1$ (blue) and $\qhat_2$ (red), normalized to their bulk brick value, for $E=5$~GeV (left) and $E=10$~GeV (right). The elliptic medium has eccentricity $e=0.9$ and effective radius $R=2.3$~fm, with orientations $\phi=60^\circ$ (top) and $\phi=90^\circ$ (bottom). Solid lines represent the unexpanded result, Eq.~\eqref{eq:qhat-i}, and dashed lines its large-energy expansion, Eq.~\eqref{eq:qhat-i-energy}. The corresponding brick result is shown in black. All remaining parameters are fixed to the values specified in Subsection~\ref{sec:transmomnum}.}
 \label{fig:qhatscomp}
\end{figure}

Figure~\ref{fig:qhatscomp} shows the evolution of the directional jet quenching parameters $\qhat_1$ (blue) and $\qhat_2$ (red) along the parton trajectory, for the medium and probe considered in Subsection~\ref{sec:transmomnum}. The solid lines correspond to the unexpanded results, Eq.~\eqref{eq:qhat-i}, while the dashed lines show their large-energy expansion, Eq.~\eqref{eq:qhat-i-energy}. Each curve is normalized to the corresponding bulk brick value, Eq.~\eqref{eq:qhat-br}, evaluated at the same accuracy, with the brick result shown in black. For $z<L$, both rates are generally smaller than in the brick, since the finite transverse extent of the wave packet and the finite range of the interaction make the parton sensitive to the absence of scattering centers beyond the edges of the medium slices. Since the finite extent of the medium along $x_1$ preferentially removes scattering centers with large separations from the parton along this direction, broadening is more strongly suppressed along $x_1$, yielding $\qhat_2>\qhat_1$. This suppression is particularly pronounced for $\phi=90^\circ$ (bottom panels), where the parton approaches the curved tip of the ellipse and both rates vanish at $z_{\max}=L$. 

For the tilted ellipse, $\phi=60^\circ$ (top panels), the two rates cross at $z\simeq L$, where one edge of the medium slice intersects the initial parton trajectory while the opposite edge remains far away. The parton then effectively probes a half-plane of scattering centers. Since centers on opposite sides of the initial trajectory contribute equally to momentum broadening in the brick, both rates are approximately half their bulk brick value.\footnote{At large energy, $|c(L)|=h(L)$ gives $W(L)=\frac12\erf[2\sqrt2\omega h(L)]\simeq\frac12$, while the even part of the slice factor reduces to $\sin[2qh(L)]/q$, which approaches $\pi\delta(q)$ for a wide slice. Since the functions $F_i$ vanish at $q=0$, Eq.~\eqref{eq:qhat-i-energy} gives $\qhat_i(L)\simeq n_0\mu^2\ell_E/4$, half of the bulk brick value, and Eq.~\eqref{eq:delta-energy} gives $\Delta\qhat(L)\simeq0$. This requires the opposite edge, at a distance $2h(L)$ from the initial trajectory, to lie well beyond both $1/\omega$ and $1/\mu$.} Beyond $L$, the medium extends up to $z_{\max}$ through slices displaced from the initial trajectory. The scattering centers sampled by the parton are then preferentially separated from it along $x_1$, favoring broadening in this direction. As a result, the ordering of the two rates reverses, $\qhat_1>\qhat_2$, until both vanish at $z_{\max}$. This additional broadening beyond the geometric path length $L$ is absent in the brick.

\begin{figure}[t!]
 \centering
 \includegraphics[width=0.8\textwidth]{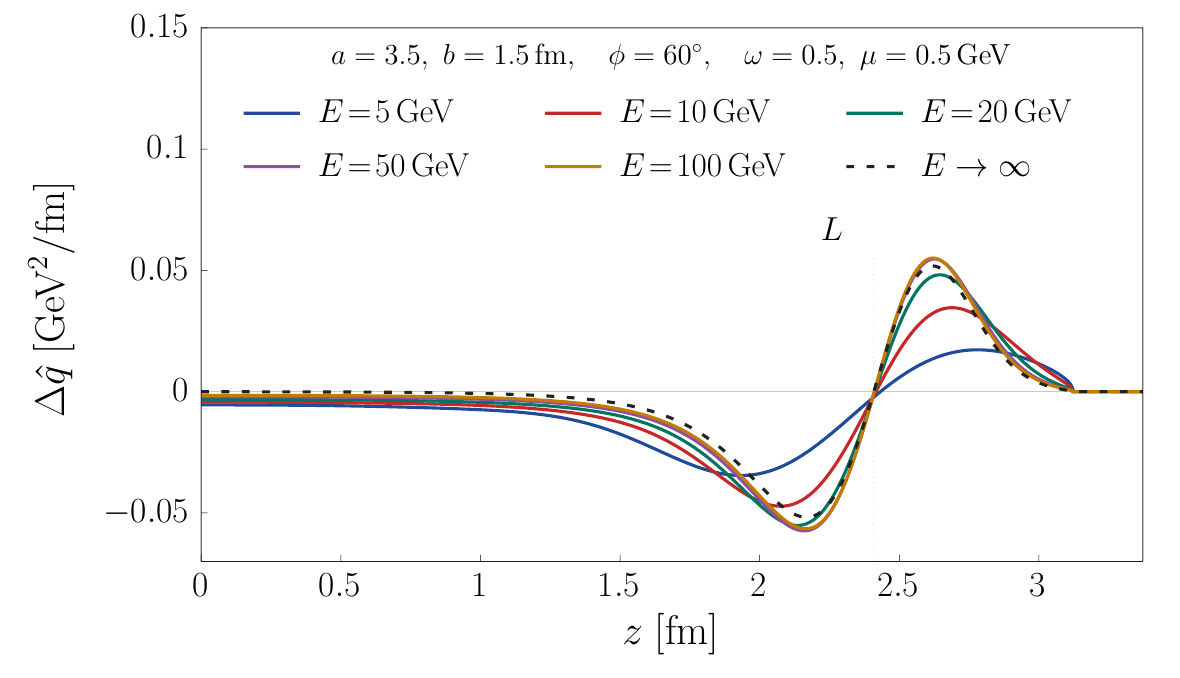}
 \caption{Directional difference of the jet quenching parameters, $\Delta\qhat=\qhat_1-\qhat_2$, along the path of a quark produced at the center of an elliptic medium with eccentricity $e=0.9$ and effective radius $R=2.3$~fm, for an orientation $\phi=60^\circ$. Solid lines show the unexpanded results for different quark energies, while the dashed line represents the energy-independent large-energy limit, Eq.~\eqref{eq:delta-energy}. All remaining parameters are fixed to the values specified in Subsection~\ref{sec:transmomnum}.}
 \label{fig:deltaqhat}
\end{figure}

The large-energy expansion reproduces these features in all cases, with better agreement with the unexpanded results at $E=10$~GeV and for the shorter path at $\phi=60^\circ$. The small deviations far from the exit arise mainly from higher-order corrections to the momentum-transfer tensor neglected in Eq.~\eqref{eq:tensor-energy}. Near the exit, they are instead dominated by the transverse motion of the parton prior to the insertion, neglected in Eq.~\eqref{eq:rho-energy}, whose effects become more pronounced with increasing path length.

In Fig.~\ref{fig:deltaqhat}, we show $\Delta\qhat$ for $\phi=60^\circ$ at different energies (solid lines), together with its large-energy limit, Eq.~\eqref{eq:delta-energy} (dashed line). At all energies, $\Delta\qhat$ changes sign at $z\simeq L$, reflecting the reversal of the ordering of the two rates. At $E=5$~GeV, the transverse motion of the parton spreads its position distribution, which smears the two lobes and reduces their extrema by up to a factor of three relative to the large-energy limit. This effect decreases rapidly with energy, as shown in Eq.~\eqref{eq:rho-energy}. The remaining differences, of about $10\%$ at $E=50$ and $100$~GeV, originate from the corrections of order $E^{-1/2}$ to the momentum-transfer tensor and therefore decrease only slowly. The dependence of $\Delta\qhat$ on the screening mass and on the size, orientation and eccentricity of the medium is explored in Appendix~\ref{sec:appdeltaqhat}.

\subsubsection{Third moment through order \texorpdfstring{$1/E$}{1/E}}\label{sec:third-energy}

To conclude this section, we consider the large-$E$ expansion of the third moment. As for the second moments, the brick solution at zero separation can be replaced by the initial Gaussian. The factor in braces in Eq.~\eqref{eq:rho-derivative} is then expanded using the small-separation behavior of $H_\Lambda$, yielding
\begin{align}
 &\frac{\omega^2qz}{E}+\frac{n_0E}{q}\left[
 H_\Lambda\left(\frac{|q|z}{E}\right)
 -\Theta(z-L)H_\Lambda\left(\frac{|q|(z-L)}{E}\right)\right]\notag\\*
 &\qquad \simeq \frac qE\left\{\omega^2z+\frac{n_0\mu^2}{4}\ell_E
 \bigl[z^2-(z-L)^2\Theta(z-L)\bigr]\right\},
 \label{eq:odd-factor-energy}
\end{align}
where the factor $z^2-(z-L)^2\Theta(z-L)$ accounts for the transverse displacement generated by scatterings in the brick prior to the insertion of $\delta\K$. Combining this result with the expansion of the momentum-transfer tensor in Eq.~\eqref{eq:tensor-energy}, we obtain
\begin{align}
 \langle p_1\bm p^2\rangle
 &\simeq\frac{n_0\mu^2}{E}\int_0^{z_{\max}}\dd z\int_q
 q\sin[qc(z)]\frac{2\sin[qh(z)]}{q}e^{-q^2/(8\omega^2)}
 \notag\\*
 &\quad\times[2\ell_E-3F_1(x)-F_2(x)]
 \left\{\omega^2z+\frac{n_0\mu^2}{4}\ell_E
 \bigl[z^2-(z-L)^2\Theta(z-L)\bigr]\right\}.
 \label{eq:third-energy}
\end{align}
This expression retains all contributions of order $\log^2(E/\mu)/E$, $\log(E/\mu)/E$ and $1/E$. The double logarithmic enhancement arises from the product of the logarithmic contribution to the momentum-transfer tensor and that associated with the transverse motion induced by scatterings in the brick. The initial momentum width, the functions $F_i$, and the constant terms in $\ell_E$ enter the single-logarithmic and non-logarithmic contributions. Retaining only the leading logarithmic contribution, the $q$ integral can be performed analytically, yielding
\begin{align}
 \langle p_1\bm p^2\rangle_{\rm DLA}
 &=\frac{n_0^2\mu^4\omega}{\sqrt{2\pi}\,E}\log^2\frac E\mu
 \int_0^{z_{\max}}\dd z\,
 \bigl[z^2-(z-L)^2\Theta(z-L)\bigr]\notag\\*
 &\quad\times\left\{e^{-2\omega^2[c(z)-h(z)]^2}
       -e^{-2\omega^2[c(z)+h(z)]^2}\right\},
 \label{eq:third-leading}
\end{align}
where the subscript denotes double logarithmic accuracy (DLA). The geometric dependence of the leading contribution enters through the positions of the two edges of each medium slice, weighted by the initial density matrix at zero separation, which encodes the spatial localization of the parton at production. The difference between these weights reflects how asymmetrically the parton probes the two boundaries, while the factor $z^2-(z-L)^2\Theta(z-L)$ accounts for the preceding propagation in the brick. Since this factor and $h(z)$ are both non-negative, the sign of the leading contribution is determined by that of $c(z)=-Bz/A$, i.e.\ $-{\rm sgn}(B)$. Thus, at large energy, the third moment is positive when the medium is displaced towards positive $x_1$, in agreement with the physical picture discussed in Subsection~\ref{sec:third}.

\begin{figure}[t!]
 \centering
 \includegraphics[width=0.49\textwidth]{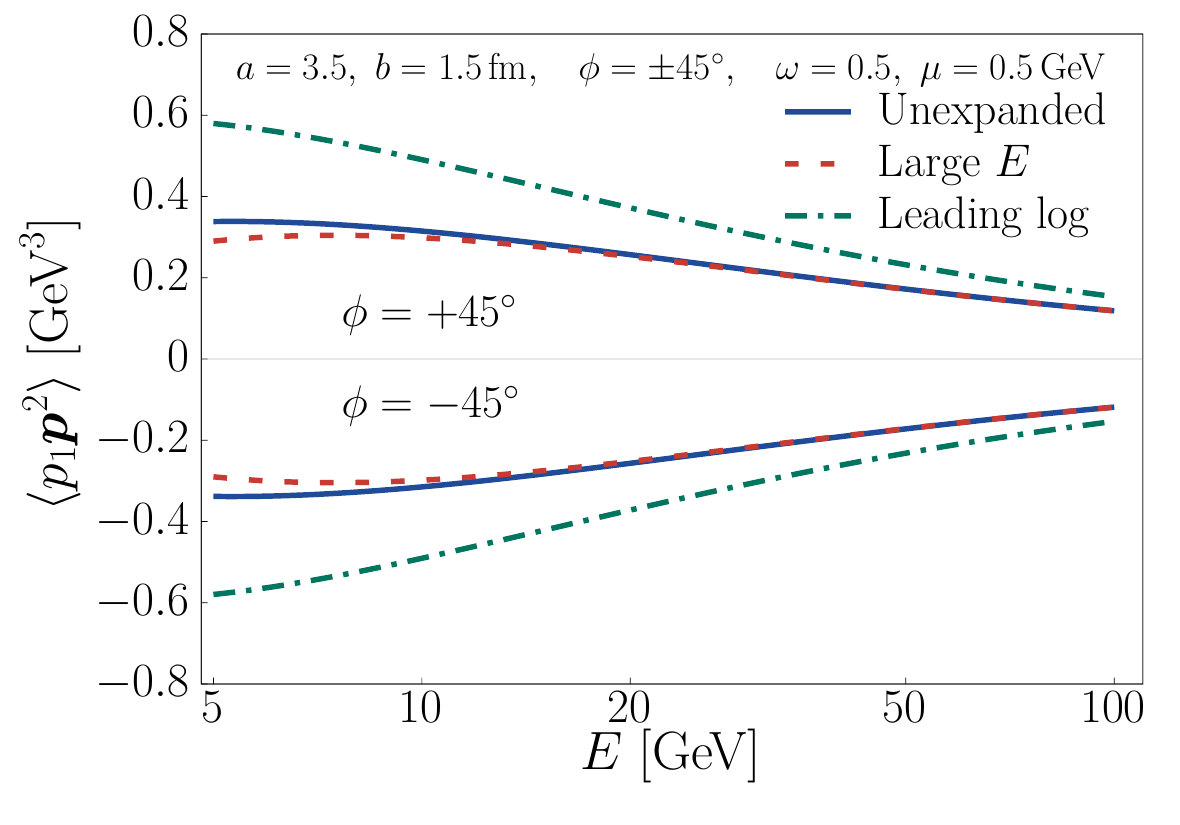}
 \includegraphics[width=0.49\textwidth]{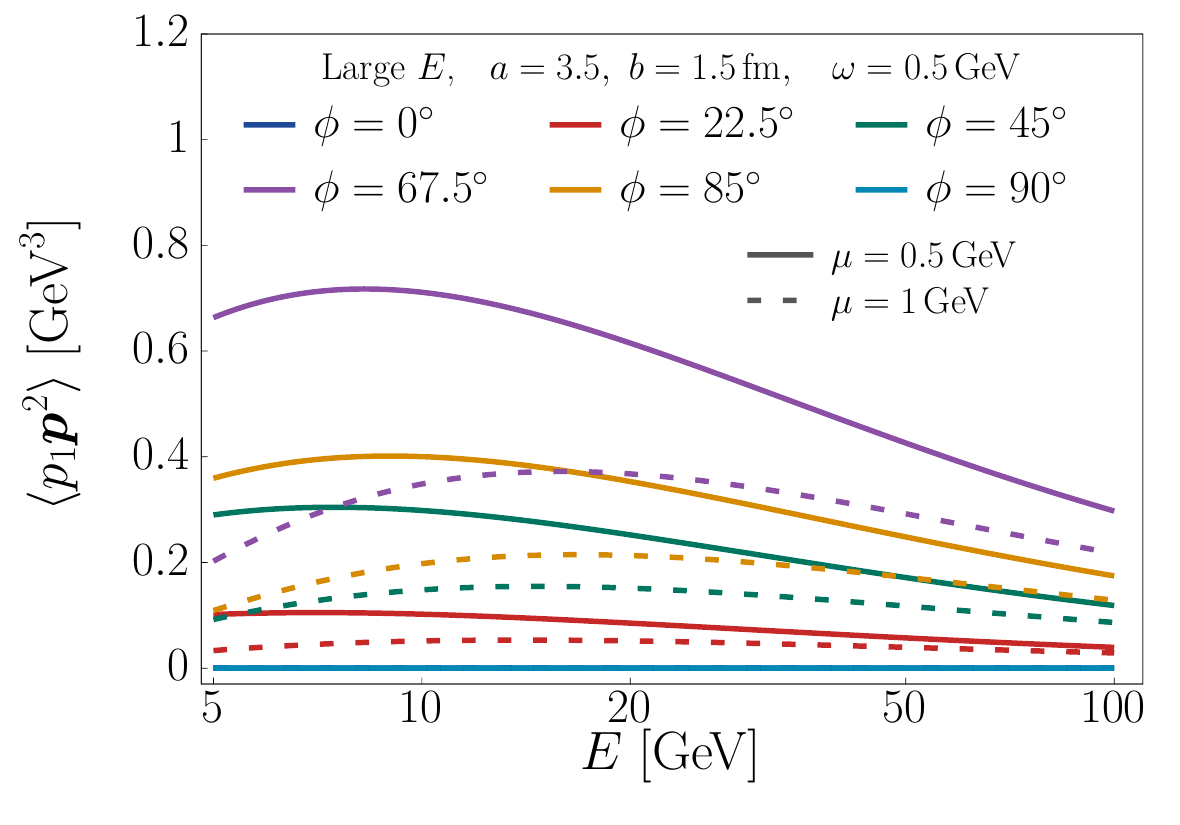}
 \caption{Left: energy dependence of the third moment $\langle p_1\bm p^2\rangle$, comparing the unexpanded result, Eq.~\eqref{eq:third} (blue), with its large-energy expansion, Eq.~\eqref{eq:third-energy} (red), and the leading double-logarithmic contribution, Eq.~\eqref{eq:third-leading} (green). Right: large-energy result, Eq.~\eqref{eq:third-energy}, for different orientations, distinguished by color, and two values of the screening mass, $\mu=0.5$~GeV (solid lines) and $\mu=1$~GeV (dashed lines), at fixed bare broadening coefficient $\qhat_0=\mu^2n_0=0.65$~GeV$^2$/fm for a quark probe.}
 \label{fig:thirdmom}
\end{figure}

As shown in the left panel of Fig.~\ref{fig:thirdmom}, the large-energy expansion in Eq.~\eqref{eq:third-energy} (red) reproduces the unexpanded result (blue) with good accuracy even at relatively low energies. In contrast, the leading double-logarithmic contribution in Eq.~\eqref{eq:third-leading} (green) captures the qualitative behavior of the third moment but approaches the unexpanded result rather slowly with increasing energy. The right panel shows the large-energy result for different orientations, distinguished by color, and two values of the screening mass, $\mu=0.5$~GeV (solid lines) and $\mu=1$~GeV (dashed lines). The third moment vanishes for propagation along both principal axes, $\phi=0^\circ$ and $\phi=90^\circ$, where the medium is symmetric with respect to the parton trajectory, and is largest at an intermediate orientation closer to the long axis. This reflects the competition between the accumulated broadening and the geometric asymmetry of the medium: while rotating the direction of propagation towards the long axis increases the path length and hence the accumulated broadening, the geometric asymmetry with respect to the parton trajectory vanishes as this axis is approached.

\section{Conclusions and Outlook}\label{sec:conclusions}

In this work, we have studied the transverse momentum broadening of an energetic parton in QCD matter with finite boundaries in a direction transverse to its propagation. We modeled the medium as a static elliptic cylinder of scattering centers with constant density, interacting through the screened GW potential, which mimics the almond-shaped overlap region of a non-central heavy-ion collision as seen by a parton produced at mid-rapidity. The boundaries break transverse translational invariance, making the parton sensitive to the transverse structure of the medium beyond its geometric path length $L(\phi)$.

Exploiting the exact solution for a transversely infinite homogeneous brick, we derived a perturbative expansion of the reduced density matrix in the difference between the elliptic and brick evolution kernels, computing the first-order correction. In this approach, multiple scatterings are resummed to all orders through the brick evolution, while the correction retains the full elliptic profile and the GW potential. Our results show that, in contrast to the brick, the transverse momentum distribution depends on the parton energy and develops an asymmetry along the bounded transverse direction for propagation at oblique angles to the principal axes of the ellipse. These geometric effects lead to substantial deviations from the brick distribution, which are well captured by the first-order correction. For the configurations considered in Subsection~\ref{sec:transmomnum}, the first-order result reproduces the full numerical solution within about $2\%$ at $E=5$~GeV and $1\%$ at $E=10$~GeV, with the largest deviation across the parameter scan in Appendix~\ref{sec:parameter-scan} reaching about $12\%$.

We then studied the first three moments of the distribution. The mean transverse momentum is conserved to all orders in the boundary correction, even when the medium is asymmetric with respect to the initial trajectory, implying no net transverse deflection. The second moments, however, differ along the two transverse directions, and we defined their rates of accumulation as the directional jet quenching parameters, $\qhat_1$ and $\qhat_2$. These parameters probe the spatial distribution of scattering centers over distances of order $1/\mu$, as sampled by the evolving wave packet. Unlike in the brick, they depend on the initial width and preceding transverse dynamics of the parton, and cannot be interpreted solely as local medium properties. The anisotropy arises from the inequivalence of the bounded and unbounded transverse directions, cannot be captured by an orientation-dependent path length alone, and persists even for propagation along the principal axes or in a circular geometry. For $z<L$, both rates are generally suppressed relative to the brick, with $\qhat_2>\qhat_1$. For a tilted ellipse, this ordering reverses beyond $L$, where scattering centers remain within reach of the parton up to $z_{\max}$, generating additional broadening absent in the brick. When the ellipse is tilted with respect to the direction of propagation, the boundaries also generate a non-vanishing third moment, $\langle p_1\bm p^2\rangle$, which changes sign when the tilt is reversed. This odd moment requires both a medium that is asymmetric with respect to the initial trajectory of the parton and the transverse motion of the parton, through which it probes regions with different densities of scattering centers depending on the direction of its transverse momentum. 

At large energy, the leading logarithmic growth of the second moments is common to both directions and is weighted by the probability of finding the parton inside the medium at each longitudinal position. Their difference, instead, approaches a finite, energy-independent value, determined by the density of scattering center, the medium geometry, the screening mass and the initial width of the wave packet. 

The present calculation can be extended in several directions. The medium considered here is static, has a sharp boundary and is unbounded along the beam axis, while the parton is produced at its center in a Gaussian state. Natural extensions include smooth density profiles, a finite extent along both transverse directions, displaced production points, the longitudinal expansion and flow of the medium, and medium-induced radiation. It would also be interesting, although challenging, to go beyond the collinear approximation underlying our framework, in order to address partons with lower energies. 

Our results show that the finite geometry of the medium notably affects the transverse momentum distributions of energetic partons, in a way that depends strongly on their orientation with respect to the event plane of the collision and on the interplay between the extent of the wave packet, the range of the screened interaction and the size of the medium. Since the deviations from the brick grow as the medium becomes smaller, as shown in Appendix~\ref{sec:parameter-scan}, finite-boundary effects are expected to be particularly relevant for jet tomography in peripheral heavy-ion and light-ion collisions. Their imprints could be searched for in jet substructure observables, as proposed for flowing matter~\cite{Barata:2023zqg} and for out-of-equilibrium matter~\cite{Barata:2025zku}, as well as in the azimuthal distribution of energetic particles, characterized by the flow coefficients $v_n$~\cite{Bahder:2024jpa}. In particular, the correlation between momentum broadening and the orientation of the medium, manifest in the anisotropic jet quenching parameters and, for tilted orientations, in the skewed momentum distributions of Fig.~\ref{fig:momdistp1} and the odd moments of Fig.~\ref{fig:thirdmom}, suggests new contributions to $v_n$. These phenomenological applications will be studied in future work.

\acknowledgments
We are grateful to João Barata, Jorge Casalderrey-Solana and Andrey Sadofyev for helpful discussions about this project. We also would like to thank the kind hospitality of the Kavli Institute for Theoretical Physics during the ``Frontiers of Quark-Gluon Matter'' workshop, where this collaboration started. EC and DP acknowledge the support of the Spanish government grants MCIU-22-PID2021-123021NB-I00 and MCIU-25-PID2024-161500NB-I00. DP is also supported by the Ramón y Cajal fellowship RYC2023-044989-I. EC was supported by a contract funded by this grant, co-funded by the ESF+, and is currently supported by a predoctoral contract of the University of Oviedo within the II Plan Plurianual de Investigación y Recursos Humanos. This material is based upon work supported by the U.S. Department of Energy, Office of Science, Office of Nuclear Physics under grant Contract Number DE-SC0011090. This research was supported in part by grant NSF PHY-2309135 to the Kavli Institute for Theoretical Physics (KITP). The authors acknowledge the use of Anthropic’s Claude and OpenAI Codex as a research-assistance tool for code development, plot production, and text editing. The scientific ideas and interpretation of the results are those of the authors.
\appendix

\section{Numerical solution of the density-matrix evolution equation}
\label{sec:appdensnum}

In this Appendix, we describe the numerical procedure used to solve the full density-matrix evolution equation, Eq.~\eqref{eq:evolution}, without performing any perturbative expansion of the evolution kernel. The resulting transverse momentum distributions are compared in Subsection~\ref{sec:transmomnum} with the semi-analytical first-order result derived in Subsection~\ref{sec:first-order}.

We start by noting that beam-direction homogeneity permits an exact reduction. Writing $x=y_1$, $y=\bar y_1$, $s=y_2-\bar y_2$ and $X=(y_2+\bar y_2)/2$, define
\begin{equation}
\sigma_s(z;x,y)=\int dX\,
\varrho\bigl((x,X+s/2),(y,X-s/2),z\bigr).
\end{equation}
The beam-direction kinetic term is proportional to $\partial_X\partial_s$ and integrates to zero. Integrating Eq.~\eqref{eq:evolution} over $X$ therefore gives
\begin{equation}
\partial_z\sigma_s
=
\frac{\ii}{2E}(\partial_x^2-\partial_y^2)\sigma_s
+
\int dX\,\K(\bm y,\bar{\bm y},z)
\varrho(\bm y,\bar{\bm y},z).
\end{equation}

As in the derivation of Eq.~\eqref{eq:deltaK-fourier}, the 
collision kernel depends on the average coordinate $\bm b$ 
only through the density profile $\eta$, which is independent 
of $X=b_2$. The kernel can therefore be taken out of the 
integral over $X$. Defining
\begin{equation}
D_s(z;x,y)
\equiv
-\K\bigl((x,s/2),(y,-s/2),z\bigr),
\end{equation}
we obtain
\begin{equation}
\int dX\,\K(\bm y,\bar{\bm y},z)
\varrho(\bm y,\bar{\bm y},z)
=
-D_s(z;x,y)\sigma_s(z;x,y),
\end{equation}
and the reduced evolution equation takes the form
\begin{equation}
\label{eq:num-evolution-reduced}
\partial_z\sigma_s
=
\frac{\ii}{2E}(\partial_x^2-\partial_y^2)\sigma_s
-D_s(z;x,y)\sigma_s.
\end{equation}
The corresponding initial condition follows from integrating 
the initial density matrix in Eq.~\eqref{eq:init-density-matrix} 
over $X$,
\begin{equation}
\sigma_s(0;x,y)=\frac{\sqrt2\,\omega}{\sqrt\pi}
\exp\!\left[-\omega^2(x^2+y^2)-\frac{\omega^2s^2}{2}\right].
\label{eq:num-evolution-initial}
\end{equation}
Introducing the screened field of an individual scattering 
center,
\begin{equation}
G_\mu(u,v)=\frac{1}{2\pi}
K_0\!\left(\mu\sqrt{u^2+v^2}\right),
\end{equation}
the rate entering Eq.~\eqref{eq:num-evolution-reduced} 
can be expressed as
\begin{align}
D_s(z;x,y)&=\frac{C_Fg^4\rho_0}{4N_c}
\int_{c(z)-h(z)}^{c(z)+h(z)}du
\int_{-\infty}^{\infty}dv\,
\left[G_\mu(x-u,s/2-v)
     -G_\mu(y-u,-s/2-v)\right]^2.
\label{eq:num-evolution-rate}
\end{align}
Here, $[c(z)-h(z),c(z)+h(z)]$ is the interval occupied by 
the scattering centers at fixed $z$, and $\rho_0$ is their 
density. As in the calculation of the first-order boundary 
correction in the main text, only the scattering centers 
are confined to the ellipse, while their screened fields 
and the density-matrix endpoint coordinates are unrestricted.

To evaluate Eq.~\eqref{eq:num-evolution-rate} numerically, 
we Fourier transform the screened field along the unbounded 
transverse direction, obtaining 
$\mathcal G_q(t)=e^{-\sqrt{q^2+\mu^2}|t|}/(2\sqrt{q^2+\mu^2})$. 
The integral over $u$ can then be performed analytically, 
splitting the integration interval at $u=x$ and $u=y$ when 
necessary. For $s=0$, the remaining Fourier integral is 
evaluated using Gauss--Legendre quadrature after the change 
of variables $q=\mu\tan\theta$. For $s\ne0$, the Fourier 
integrals are recast as nonoscillatory integrals involving 
modified Bessel functions, which are tabulated and interpolated 
using cubic splines. This procedure avoids performing 
oscillatory quadrature for each matrix entry.

We evolve the reduced density matrix $\sigma_s$ using the second-order
Strang splitting method~\cite{Strang1968}. The kinetic operator is diagonal in momentum space, while the
collision operator is diagonal in position space. We use a Fourier
transform and its inverse to apply each operator in the basis in
which it is diagonal. In each Strang step, a full kinetic step is
placed between two collision half-steps, both evaluated at the
midpoint of the interval. The nonzero commutator of the two operators gives a sequential split
an $\mathcal O(\Delta z^2)$ error per step, which accumulates to an
$\mathcal O(\Delta z)$ error over a fixed propagation length. The
symmetric placement of the two half-steps cancels this leading
commutator term, giving second-order accuracy in $\Delta z$ for
smooth evolution.

We discretize both endpoint coordinates on the same periodic interval
of length $I$, using $N$ points,
\begin{equation}
x_j=-I/2+j\Delta x,\qquad \Delta x=I/N,\qquad
R^{(s)}_{jk}=\Delta x\,\sigma_s(x_j,x_k).
\end{equation}
The initial discrete packet is normalized once, and no normalization is
applied during propagation. Let $F$ be the unitary discrete Fourier
transform and $p_m=2\pi m/I$ its momentum grid. Over a step
$\Delta z$, free propagation is applied through
\begin{equation}
U_E(\Delta z)=F^\dagger
\operatorname{diag}_m\!\left[
e^{-i\Delta z\,p_m^2/(2E)}\right]F.
\end{equation}
The collision and kinetic operators are combined with the symmetric
split step
\begin{align}
R^{(a)}_{jk}
&=e^{-\Delta z D_s(z+\Delta z/2;x_j,x_k)/2}R^{(s)}_{jk}(z),
\\
R^{(b)}&=U_E(\Delta z)R^{(a)}U_E^\dagger(\Delta z),
\\
R^{(s)}_{jk}(z+\Delta z)
&=e^{-\Delta z D_s(z+\Delta z/2;x_j,x_k)/2}R^{(b)}_{jk}.
\label{eq:num-evolution-step}
\end{align}
The kinetic map is implemented with FFTs and is exact on the spectral grid. A mesh based on $z=z_{\max}\sin\theta$ resolves the closing medium slice. It also includes the wave packet midpoint exit $L$ as an exact cell boundary for the brick comparison. Rates are evaluated at the arithmetic midpoint of each cell. Evolution stops at $z_f=z_{\max}$, since subsequent free propagation leaves the momentum marginals unchanged.

For the in-plane marginal, only the $s=0$ evolution is needed. The
momentum diagonal gives probabilities per bin, so
\begin{equation}
P_1(p_m)=\frac{\bigl[F R^{(0)}(z_f)F^\dagger\bigr]_{mm}}{\Delta p},
\qquad \Delta p=\frac{2\pi}{I}.
\label{eq:num-evolution-p1}
\end{equation}
The complex matrix is retained throughout, including the odd contribution
to $P_1$ that can arise for a tilted source distribution.
For the beam-direction marginal, we evolve a set of nonzero separations
and compute
\begin{equation}
H_2(s)=\operatorname{Tr}R^{(s)}(z_f),\qquad
P_2(p_2)=\frac{1}{\pi}\int_0^\infty ds\,
\cos(p_2s)H_2(s).
\label{eq:num-evolution-p2}
\end{equation}
Beam-reflection symmetry makes $H_2(s)$ real and even. Only
$H_2(0)=1$ is a normalization condition; its values at $s\ne0$ must
remain those produced by the evolution. The cosine transform uses
Gauss--Legendre quadrature on a finite interval whose extent and
resolution are checked independently.

The results produced in this paper use $N=1024$, $I=16$ fm and
$\Delta z\leq0.02$ fm. The zero-separation kernel uses 128 quadrature
nodes, and the nonzero-separation kernel uses 16385 table points.
For $P_2$, 64 separation nodes are used up to
$s_{\max}=\sqrt2\sqrt{-\ln(10^{-12})}/\omega$, where the initial
Gaussian factor has fallen to $10^{-12}$. The periodic boundary and finite momentum bandwidth are numerical
approximations. We monitor trace conservation at $s=0$, Hermiticity,
nonnegativity of the full momentum marginal, and populations near the
coordinate and momentum-grid edges. Selected refinements vary the
box size, spatial resolution, longitudinal step, kernel evaluation
and separation quadrature. The first-Dyson integral in Eq.~\eqref{eq:main-density} is
also checked against the first response evolved on the same grid.

\section{Parameter scan of the momentum distribution}\label{sec:parameter-scan}

In this Appendix we present further comparisons of the transverse momentum distribution between the brick results, the first Dyson correction and the full numerical density matrix evolution, complementing those already presented in Subsection~\ref{sec:transmomnum}. Different colors correspond to different medium sizes: small, in blue, intermediate, in green, and large, in purple, with semiaxes $(a,b)=(1,0.435),(2,0.87),(4,1.74)$ fm, respectively. Line types identify screening masses or packet widths. The probe is a quark, for which we fix the bare quenching parameter $\hat q_{0}=0.65\,\mathrm{GeV}^2/\mathrm{fm}$, as in the main text. Note that the screening comparison at fixed density and coupling yields different mean free paths at different $\mu$, i.e. $n_0=\hat{q}_{0}/\mu^2$, which means that a smaller screening implies more frequent collisions albeit with a smaller characteristic momentum transfer. The angle is measured from the short axis, so $90^\circ$ follows the long axis.

\begin{figure}[t!]
\centering
\includegraphics[width=0.96\linewidth]{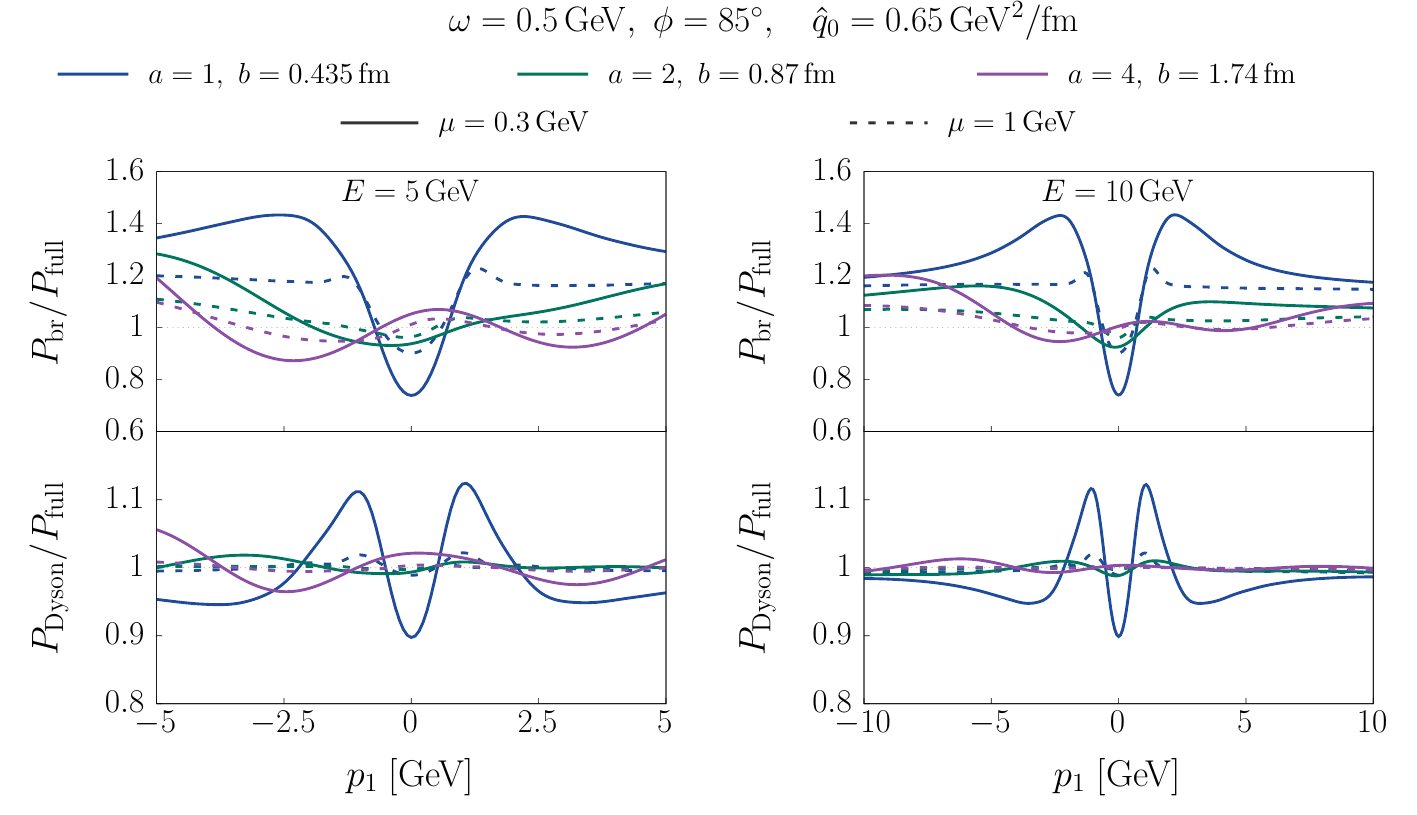}
\caption{Ratios of the brick (upper panels) and total first-Dyson result (lower panels) to the full $P_1$, at $\phi=85^\circ$ and $\omega=0.5$ GeV. Columns show $E=5$ and $10$ GeV. Colours distinguish the three ellipse sizes; solid and dashed lines denote $\mu=0.3$ and $1$ GeV.}
\label{fig:scan-appendix-screening-ratios-phi85}
\end{figure}

\begin{figure}[t!]
\centering
\includegraphics[width=0.96\linewidth]{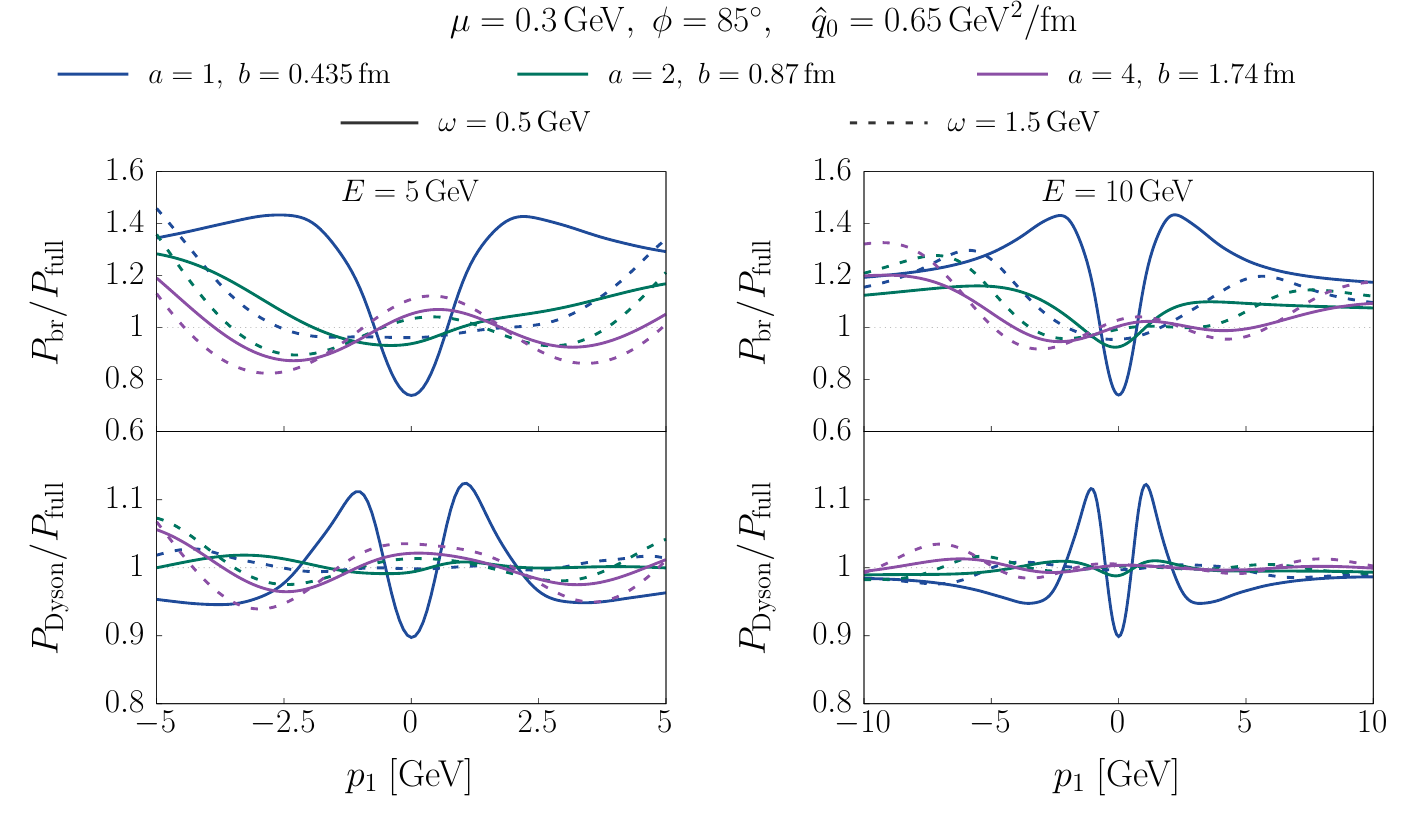}
\caption{The same ratios as Fig.~\ref{fig:scan-appendix-screening-ratios-phi85}, at $\phi=85^\circ$ and $\mu=0.3$ GeV, comparing $\omega=0.5$ GeV (solid) and $1.5$ GeV (dashed). Colours identify the three sizes; columns show $E=5$~GeV (left) and $10$~GeV (right).}
\label{fig:scan-appendix-packet-width-ratios-phi85}
\end{figure}

Figure~\ref{fig:scan-appendix-screening-ratios-phi85}
confronts the brick and first-Dyson spectra with the full result at
$\phi=85^\circ$, for two different values of the screening mass: $\mu=0.3$ GeV in solid lines and $\mu=1$ GeV in dashed lines. We observe that as the field extends further beyond the source boundary, for smaller $\mu$, one gets larger departures from the full result, especially so for the brick benchmark, reaching $\mathcal{O}(50\%)$ for the small-sized ellipse. As the ellipse size increases, the size of the relative discrepancies is less dependent on $\mu$ because the screened field range $1/\mu$ is increasingly smaller than the medium curvature radius $\sim b^2/a$ at $\phi=85^\circ$, reducing the impact of boundary effects. Additionally, for larger sizes a larger fraction of total broadening is imprinted in the bulk of the medium where descriptions are more similar.

The size and initial width dependence presented in Fig.~\ref{fig:scan-appendix-packet-width-ratios-phi85} is not uniformly monotonic.
A broad initial spatial packet ($\omega=0.5$ GeV) is particularly sensitive
to the smallest medium, whereas for the two larger media the discrepancies increase for $\omega=1.5$~GeV. This is because increasing $\omega$ narrows the initial spatial packet but increases its momentum spread and subsequent transverse spreading. Longer paths and lower energies enhance the latter effect.

To conclude, from these scans we observe that the largest deviations of the first Dyson correction reach only $\sim 12$\% even for the smallest ellipse size and with a rather low value for the screening mass.

\section{Parameter scan of anisotropic jet transport coefficients}
\label{sec:appdeltaqhat}

In this Appendix we present a suite of results employing the large-energy expression Eq.~\eqref{eq:delta-energy}, involving its dependence on the screening mass, the system size and eccentricity, for $\Delta\hat q=\hat q_1-\hat q_2$ at first order in the boundary Dyson correction. All curves correspond to a quark probe and the width of the initial distribution in transverse momentum space is $\omega=0.5$~GeV. The density and coupling are held fixed, corresponding to a bare broadening coefficients of $\hat q_{0}=0.65$~GeV$^2$/fm, as done in Subsection~\ref{sec:transmomnum}.

\begin{figure}[t!]
    \centering
    \includegraphics[width=0.49\linewidth]{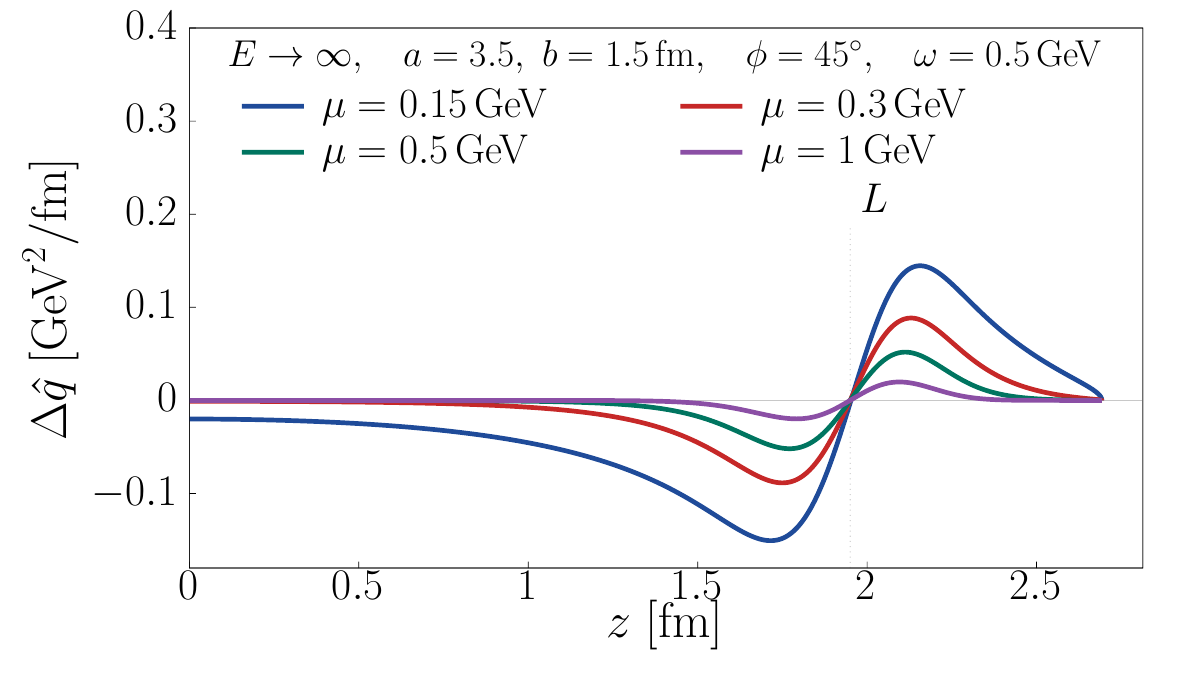}
    \includegraphics[width=0.49\linewidth]{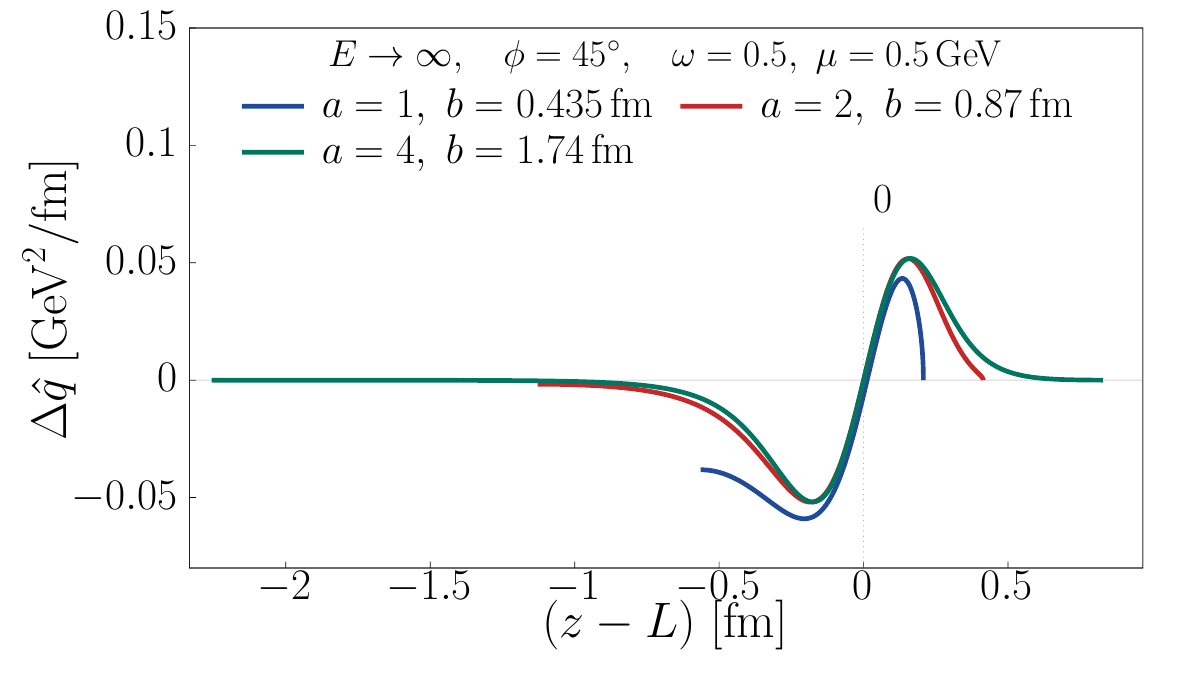}
    \caption{
    Left: Screening-mass dependence of the large-energy difference
    $\Delta\hat q=\hat q_1-\hat q_2$, for
    $a=3.5$~fm, $b=1.5$~fm, $\phi=45^\circ$, and
    $\omega=0.5$~GeV. The bare broadening normalization is
    held fixed. The faint vertical line marks the
    central-ray exit $L$.
    Right: Size dependence of $\Delta\hat q$ at fixed aspect ratio,
    for semiaxes $(a,b)=(1,0.435)$, $(2,0.87)$, and
    $(4,1.74)$~fm. Here $\phi=45^\circ$,
    $\mu=0.5$~GeV, and $\omega=0.5$~GeV,
    plotted against $z-L$ to align the central-ray exits.
    }
    \label{fig:delta-qhat-mu-size}
\end{figure}

At fixed geometry and orientation, decreasing the screening
mass $\mu$ increases the magnitude of both the negative and
positive lobes of $\Delta\hat q$, as shown in the left panel of Fig.~\ref{fig:delta-qhat-mu-size}. This reflects the increased
sensitivity to the medium geometry when the screened fields
extend over larger transverse distances. Regarding the system size dependence, enlarging the ellipse
at fixed aspect ratio shifts the boundary response to larger
$z$. When plotted against $z-L$, as done in the right panel of Fig.~\ref{fig:delta-qhat-mu-size}, the two larger systems exhibit
nearly coincident profiles near the exit, whereas the smallest
ellipse has a reduced positive lobe. This interesting observation suggests that the
local boundary response approaches a size-independent profile
controlled by the screening and wave packet scales.

\begin{figure}[t!]
    \centering
    \includegraphics[width=0.49\linewidth]{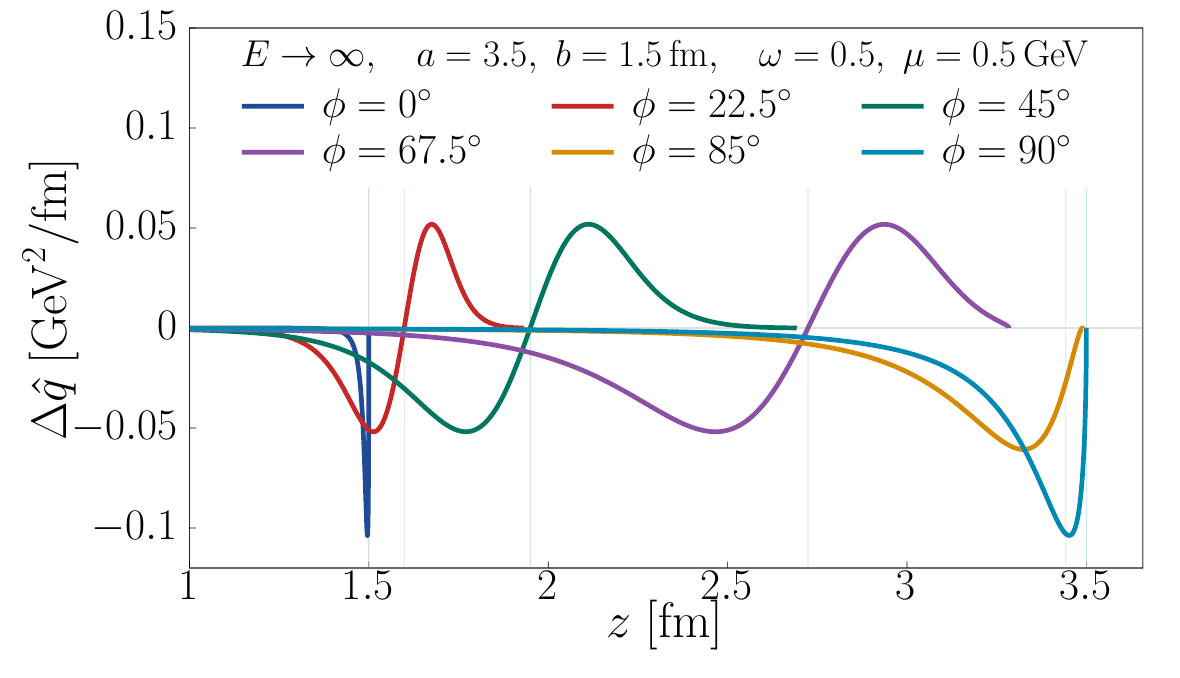}
    \includegraphics[width=0.49\linewidth]{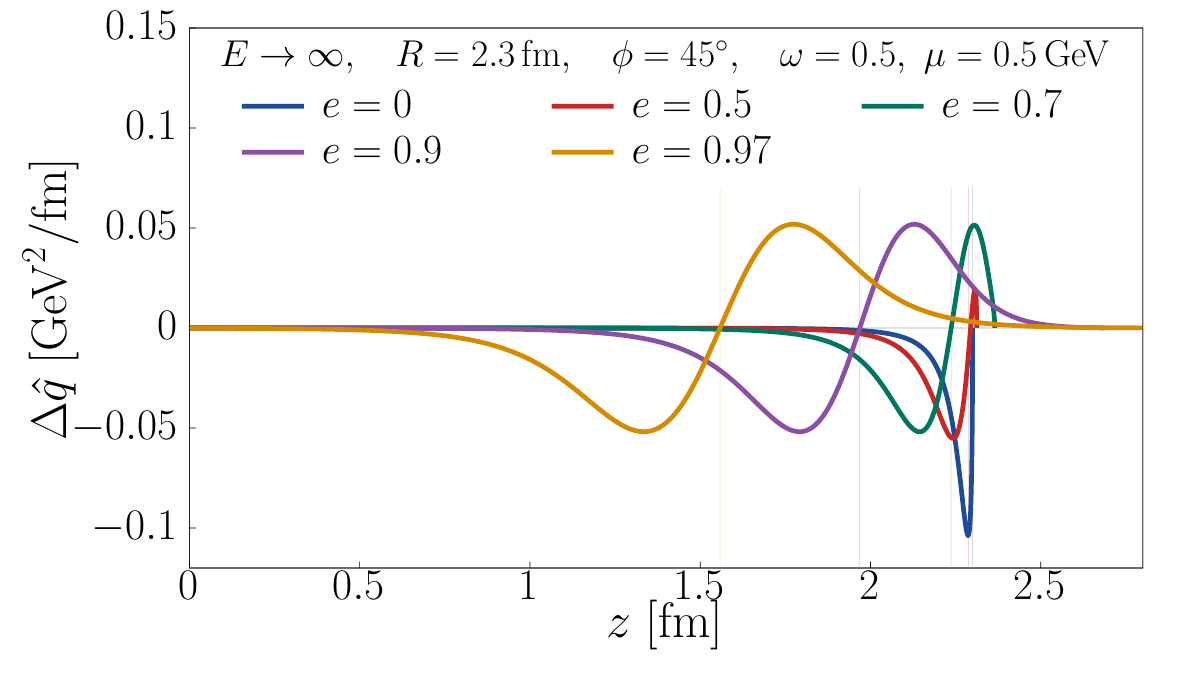}
    \caption{
    Left: Orientation dependence of $\Delta\hat q$, for
    $a=3.5$~fm, $b=1.5$~fm, $\mu=0.5$~GeV, and
    $\omega=0.5$~GeV. Angles are measured from the short
    axis. Faint vertical lines mark $L(\phi)$ in the
    colour of the corresponding curve.
    Right: $\Delta\hat q$ for different geometric
    eccentricities $e$ at fixed $R=\sqrt{ab}=2.3$~fm.
    The propagation angle is $\phi=45^\circ$, measured from
    the short axis, with $\omega=0.5$~GeV and $\mu=0.5$~GeV.
    }
    \label{fig:delta-qhat-orientations-ecc}
\end{figure}

We now move to the orientation scan presented in the left panel of Fig.~\ref{fig:delta-qhat-orientations-ecc}. For propagation along the short axis, i.e. $\phi=0^\circ$, anisotropies are only sizeable very close to the boundary. 

This contrasts with propagation along the long axis, $\phi=90^\circ$, where the parton exits through the more curved tip of the ellipse. There the medium slices narrow gradually, so that the parton traverses narrow slices over a much longer distance than at $\phi=0^\circ$. The absence of an effect beyond $z=L(\phi)$ for $\phi=0^\circ$ and $90^\circ$ follows simply from $z_{\max}=L(\phi)$ for propagation along a principal axis. At intermediate orientations we observe the expected inversion of $\Delta \hat{q}$, whose detailed shape before and after $z=L(\phi)$ reflects the anisotropic distribution of sources along the quark path, especially that near the boundary. The right panel of Fig.~\ref{fig:delta-qhat-orientations-ecc} shows the eccentricity dependence of $\Delta\hat q$ at fixed $R=\sqrt{ab}=2.3$~fm, so that the ellipse area remains constant. Increasing $e$ shortens the central-ray path at $\phi=45^\circ$ and increases the interval between its exit $L$ and the last medium slice $z_{\max}$. A positive post-exit lobe develops for every tilted geometry, although it is confined to a very narrow region at small eccentricities. Only in the circular case, for which $z_{\max}=L$, the difference remains negative throughout the medium. At large eccentricities, the positive region widens while its peak remains nearly unchanged.

\bibliographystyle{JHEP}
\bibliography{main}

\end{document}